\documentclass[reprint,amsmath,amssymb,prx,superscriptaddress,twocolumn,longbibliography,nofootinbib,floatfix]{revtex4-2}
\usepackage{graphicx} 
\usepackage{xcolor}
\usepackage[colorlinks=true,allcolors=blue]{hyperref}

\usepackage{amsthm}
\newtheorem{theorem}{Theorem}[section]
\newtheorem{lemma}[theorem]{Lemma}

\newcommand{\Sset}{\mathcal S}
\newcommand{\given}{\,\vert\,}
\usepackage{mathtools}

\makeatletter
\newcommand{\appendixcontents}{%
  \begingroup
  \let\app@saved@contentsline\contentsline
  \let\contentsline\@gobblefour
  \def\appendix@toc{\let\contentsline\app@saved@contentsline}%
  \let\l@subsubsection\@gobbletwo
  \renewcommand{\tocname}{Appendix contents}%
  \tableofcontents
  \endgroup
}
\makeatother

\makeatletter 
\renewcommand\onecolumngrid{
\do@columngrid{one}{\@ne}
\def\set@footnotewidth{\onecolumngrid}
\def\footnoterule{\kern-6pt\hrule width 1.5in\kern6pt}
}
\renewcommand\twocolumngrid{
        \def\footnoterule{
        \dimen@\skip\footins\divide\dimen@\thr@@
        \kern-\dimen@\hrule width.5in\kern\dimen@}
        \do@columngrid{mlt}{\tw@}
}
\makeatother

\newcommand{\algfull}{Patchwork Propagation}
\newcommand{\algshort}{PwP}
\newcommand{\umbrella}{Markov cover method}
\newcommand{\umbrellas}{Markov cover methods}

\begin{document}

\title{Exploiting system geometry and spatial Markovianity to simulate quantum circuits}
\date{\today}
\author{Manuel S. Rudolph}
\affiliation{Institute of Physics, Ecole Polytechnique F\'{e}d\'{e}rale de Lausanne (EPFL),   Lausanne, Switzerland}
\affiliation{Centre for Quantum Science and Engineering, Ecole Polytechnique F\'{e}d\'{e}rale de Lausanne (EPFL),   Lausanne, Switzerland}

\author{Zo\"{e} Holmes}
\affiliation{Institute of Physics, Ecole Polytechnique F\'{e}d\'{e}rale de Lausanne (EPFL),   Lausanne, Switzerland}
\affiliation{Centre for Quantum Science and Engineering, Ecole Polytechnique F\'{e}d\'{e}rale de Lausanne (EPFL),   Lausanne, Switzerland}

\begin{abstract}
Quantum systems are generally hard to simulate, but physical structure can make them tractable. Low entanglement and low magic provide two familiar routes to efficient simulation but are not the only options. Here we exploit \textit{spatial Markovianity}, the ability to predict missing correlations from nearby reduced density matrices, as a complementary resource. Our \umbrellas{} evolve reduced states on overlapping patches and conditionally estimate the moments required by each gate. Conditional mutual information between Pauli measurement outcomes bounds the approximation error. Recent heavy-hex tilted-Ising Floquet experiments have challenged classical simulation even on supercomputers, with tensor-network methods struggling with entanglement growth and lattice loops and with Pauli propagation missing the expected late-time oscillations. On a laptop, our method convincingly reproduces the quantum experiments on 51 qubits and extends to the larger 74-qubit case. We further apply our \umbrellas{} to fermionic dynamics and thermal state preparation, showcasing their flexibility for general-purpose simulation of quantum systems.  
\end{abstract}

\maketitle

Quantum many-body systems are widely believed to be hard to simulate classically in general~\cite{feynman1982simulating,lloyd1996universal,daley2022practical,childs2018toward}, but this should not stop us from trying. The art of classical simulation is identifying the structure, and associated resources, that enable a more efficient description.
In recent years the study of the hardness of simulating quantum systems has increasingly focused on two axes: entanglement~\cite{jozsa2003role,Vidal2003Efficient} and magic~\cite{bravyi2005universal,veitch2014resource,howard2017application,bravyi2016improved,bravyi2019simulation}. As understood conventionally, tensor networks~\cite{orus2014practical,biamonte2017tensor} work well for systems with low entanglement and close-to-1D~\cite{white1992density,Vidal2003Efficient,perez2006matrix,schollwock2011density} or non-loopy topologies~\cite{tindall2023gauging,tindall2023efficient,evenbly2026loop,gray2026tensor}. Pauli propagation~\cite{rudolph2023classical,broers2024exclusive,rudolph2025pauli,beguvsic2024fast,beguvsic2024real,lerch2024efficient} exploits low magic with little restriction on geometry and can estimate selected low-weight observables in chaotic systems~\cite{angrisani2024classically}.
For other approaches, such as neural-network quantum states~\cite{carleo2017solving}, the features that govern their accuracy remain less understood~\cite{deng2017quantum,passetti2022can,lange2024architectures}.

Here we introduce a family of simulation algorithms that we call \textit{\umbrellas{}}, which exploit local predictability or \textit{spatial Markovianity}~\cite{hayden2004structure,leifer2008quantum,poulin2011markov,brown2012quantum,fawzi2015quantum,kato2019quantum,sang2025stability}. At their core, \umbrellas{} represent quantum states via overlapping reduced density matrices (RDMs) on selected subsets of sites that we call \textit{patches}. How to cover the system in patches is in principle arbitrary (including loops or irregularly sized patches) and opens up the possibility of exploiting knowledge of the system geometry. Natural patch choices include patches containing connected sites or those covering sites that will be measured. The size and number of patches control the computational cost of the algorithm.

From the perspective of each patch, the rest of the system acts as an \textit{environment}, whose effect under the action of gates we model via so-called \textit{closures}. The accuracy of the \textit{conditional} closure we employ depends on how well long-range or high-order correlations can be approximated via the lower-order information stored inside the patches. We show that its error is low for systems that are spatially Markovian, in the sense that the relevant Pauli measurement outcomes are approximately conditionally independent once the conditioning outcomes are known. That is, the properties of a local subsystem depend only weakly on far qubits once we condition on its immediate surroundings. 

The reach of classical simulation keeps shifting as new methods find structure in quantum-device experiments~\cite{tindall2023efficient,  liao2023simulation, beguvsic2024fast, rudolph2023classical, tindall2025dynamics,mauron2025challenging,mandra2025heuristic}.
A recent demonstration of this kind is the superconducting qubit simulation of a tilted-field Ising Floquet circuit in Ref.~\cite{leviatan2026resolving} that was reported to apparently lie beyond the capability of classical techniques. 2D tensor networks contracted via belief propagation (BP PEPS)~\cite{tindall2023gauging,tindall2023efficient,rudolph2025simulating} could not keep up with the entanglement growth in the system and diverged, while Pauli propagation employed on the Fugaku supercomputer~\cite{broers2025scalable} could not reveal the expected late-time oscillation that the quantum device exhibited.

\begin{figure*}
    \centering
    \includegraphics{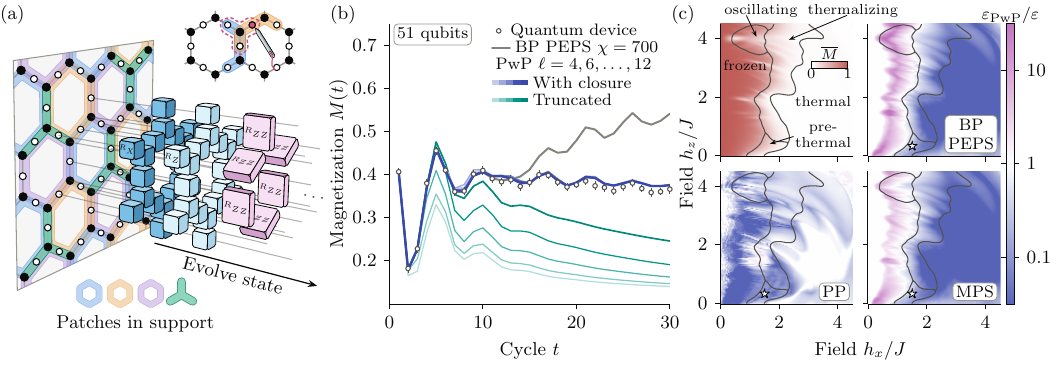}
    \caption{\textbf{\algfull{} and the tilted-field Ising Floquet circuit on heavy-hex lattices.} (a) Patchwork Propagation evolves the reduced density matrices of overlapping patches of qubits through the gates of the circuit. Here the patches are the 12-qubit loops of the lattice (blue, orange, purple) and connected sets of up to $\ell$ qubits, a few of which are shown for $\ell=7$ (green). Inset: a gate that reaches the magenta qubit requires the moment of a Pauli string on the outlined qubits, which no single patch contains. A conditional closure rule estimates this moment by sewing together the moments of two overlapping patches. (b)~Simulating the experiment presented in Ref.~\cite{leviatan2026resolving}. On 51 qubits, the magnetization $M(t)$ from Patchwork Propagation with conditional closure (blue) follows the error-mitigated hardware data (circles) through all 30 cycles, including the pre-thermal plateau and its late-time oscillations. With truncation instead (green) the plateau is lost, and the BP PEPS simulation of that work at bond dimension $\chi=700$ drifts away from it. Patch sizes are $\ell=4,6,\ldots,12$, lighter for smaller $\ell$. (c)~Dynamical regimes of the same circuit on two adjacent loops (21 qubits) as a function of the fields $h_x$ and $h_z$. The top left map shows the exact magnetization $\overline{M}$ averaged over cycles 20 to 30, with the regimes outlined. The other maps show the late-time error of Patchwork Propagation relative to that of BP PEPS, Pauli propagation (PP) and matrix product states (MPS) at equal real-coefficient count, with blue indicating where Patchwork Propagation is more accurate. The star marks the fields of the experiment.}
    \label{fig:qedma-floquet}
\end{figure*}

We demonstrate our implementation of a \umbrella, called \algfull{} (\algshort), on the above-mentioned Floquet circuits from Ref.~\cite{leviatan2026resolving}. Using an increasing amount of computational resources, i.e., larger RDMs, we show that we can recover accurate expectation values as a function of Floquet cycles, including the expected late-time oscillations that have so far escaped classical methods. Beyond the 51-qubit setup in Ref.~\cite{leviatan2026resolving}, we also produce expectation curves for the 74-qubit variant for which only individual predictions on quantum hardware exist. The entirety of our numerical analysis for this case cost under 6 Swiss francs on the EPFL university cluster JED, with the majority of the quality being achievable in under 2 minutes on a laptop. 

To understand where this performance extends, we compare classical methods across the tilted Ising model’s dynamical regimes, relating their storage to spatial Markovianity, entanglement, and magic. This reveals distinct niches for classical simulation across the phase diagram, reflecting the physical resources each method exploits. In particular, spatial Markovianity persists in thermalizing and prethermal regimes even as entanglement and magic grow, suggesting that thermal applications are promising for Markov cover methods. We pursue this by simulating Gibbs state preparation on a 79-qubit Kagome lattice, improving on previously reported classical results.
Finally, our companion work~\cite{minervini2026sampling} enables sampling from these approximate states, supporting applications including quantum Boltzmann machines, quantum optimization and sample-based quantum diagonalization.\\

\paragraph*{\textbf{Representing and propagating quantum states.}}
We use the term \emph{Markov cover} for a representation of a quantum state through reduced density matrices (RDMs) on overlapping patches, chosen according to the system geometry, with information in their overlaps used to condition predictions of missing correlations. We call the family of simulation methods that evolve this representation \umbrellas{}. Our algorithm, \algfull{}, is one implementation, propagating the moments of the patch RDMs through successive quantum operations.

Following a local-state approach to quantum dynamics~\cite{kvorning2022time,artiaco2024efficient}, we use a fixed family $\mathcal L$ of patches covering the sites. Unless stated otherwise, the patches are all connected sets of at most $\ell$ sites, and we call $\ell$ the patch size. For a patch $S$, we choose a basis $\mathcal P(S)$ of operators on $S$ and describe the RDM $\rho_S$ of the patch by the moments
\begin{equation}
    m_P=\operatorname{Tr}[\rho_S P],\qquad P\in\mathcal P(S),
\end{equation}
namely by the expectation values of the basis operators. Any basis of products of local operators that contains the identity can be used. For qubits, we use Pauli operators, the products of $I,X,Y,Z$ on $S$, and for fermionic modes, Majorana monomials~\cite{miller2025simulation,d2025majorana} or Dirac strings~\cite{naidu2026dirac} built from creation and annihilation operators. Since $\mathcal P(S)$ is a basis, the $4^{|S|}$ moments of a patch specify its RDM. For Pauli operators, for example, they are the normalized coefficients of the expansion
\begin{equation}
\rho_S=2^{-|S|}\sum_{P\in\mathcal P(S)}m_P P,
\label{eq:patch}
\end{equation}
and other bases have expansions of a similar kind. 

Overlapping RDMs contain shared information, so storing them separately would duplicate moments. For example, the three-site patches $A=\{1,2,3\}$ and $B=\{2,3,4\}$ both contain the single-site moments and two-site moments on sites $2$ and $3$. Thus, to efficiently and unambiguously describe the RDMs on overlapping patches, we define the set of operators $\Sset$ in our cover and their moments $\mathbf m$ as 
\begin{equation}
\Sset=\bigcup_{S\in\mathcal L}\mathcal P(S),
\qquad
\mathbf m=(m_P)_{P\in\Sset},
\label{eq:stored-moments}
\end{equation}
which amounts to $|\Sset|$ numbers, stored in the data structure described in App.~\ref{app:storage}.

In our implementation, we fix the set of moments that are stored, and the initial moments are derived from the initial state. Note that we need not additionally store the basis elements in a pair $P \rightarrow m_P$ (e.g., as is done in Pauli propagation~\cite{rudolph2025pauli}), but rather each operator indexes a fixed position in our data structure. Our single-precision implementation therefore requires approximately $65$GB of memory per $10^{10}$ stored moments (including auxiliary data structures).

We then propagate the stored moments under successive operations, such as quantum gates, real or imaginary time Trotter steps, or general quantum channels. We go into more detail below, and Fig.~\ref{fig:algorithm-resources}(a) in Appendix~\ref{app:algorithm-overview} summarizes the core propagation loop. 
At the end of the simulation, the propagated moments specify the approximate RDMs on all retained patches. For any observable $O=\sum_{P\in\Sset}o_P P$, its expectation is estimated directly as
\begin{equation}
\langle O\rangle =\sum_{P\in\Sset}o_P m_P.
\label{eq:retained-readout}
\end{equation}
Thus one simulation automatically supplies the ability to estimate every observable in the cover, including sums of local terms distributed across the system. If observables are non-local or higher-weight, one can manually add patches to connect the corresponding sites, allowing them to be estimated as well. 
Our companion work~\cite{minervini2026sampling} additionally shows how the evolved state can be sampled autoregressively to produce samples from a (potentially approximate) distribution.

Now let us turn our attention to the update of moments under the action of operations. Given we are working in an operator basis, moments are updated according to their Heisenberg picture maps. For a unitary $U$, the new moment $m_P'$ for an operator $P$ reads
\begin{equation}
m_P'= \operatorname{Tr}[\rho\,U^\dagger P U].
\label{eq:general_update}
\end{equation}
As a concrete example, consider a Pauli rotation $U=e^{-i\theta G/2}$ with Pauli generator $G$. Mirroring the standard rules of Pauli propagation~\cite{rudolph2025pauli}, a moment is unchanged when $P$ commutes with $G$, but otherwise the moment of $P$ is updated via 
\begin{equation}
m_P' =\cos\theta\,m_P+\sin\theta\,m_Q,
\qquad Q=iGP.
\label{eq:update}
\end{equation}
When $Q$ lies within a retained patch, this update can be evaluated exactly. However, if $Q$ extends beyond the stored patches, its moment is unavailable, and we need a rule for approximating its contribution. The same is true for other gates or other bases, where a gate maps each moment to a short linear combination of moments, and the same question arises for every term whose operator extends beyond the patches.

The simplest approximation is \textit{truncation}, i.e., assigning an unavailable $Q$ the moment $m_Q = 0$. This is a valid choice, but omits the influence of higher-order correlations on the evolution. In other words, the effect of the untracked complement or environment to the patches is modeled as never acting back onto them. For problems with limited operator spreading this strategy can be effective.\\

\paragraph*{\textbf{Truncated fermionic Patchwork Propagation.}}

\begin{figure}[t]
    \centering
    \includegraphics{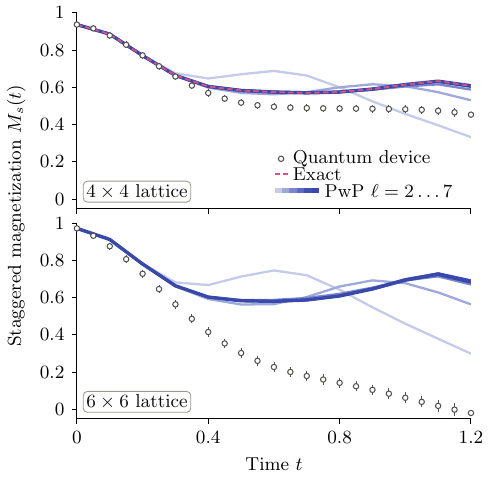}
    \caption{\textbf{Fermi-Hubbard dynamics on $4\times4$ and $6\times6$ lattices.} Staggered magnetization $M_s(t)$ of a N\'eel state with a hole near the center, evolved under the Trotterized Fermi-Hubbard circuit of Ref.~\cite{alam2025programmable} at $U=8$ with $\pi$ flux. Patchwork Propagation in the Dirac (fermionic creation and annihilation) operator basis at patch sizes $\ell=2$ to 7, lighter for smaller $\ell$, and the error-mitigated hardware data of their Fig.~4 (circles). Top: the exactly verifiable $4\times4$ lattice, with the exact circuit simulation (dashed). Bottom: the $6\times6$ lattice.}
    \label{fig:hubbard6x6}
\end{figure}

One successful application of Patchwork Propagation using moment truncation is illustrated in Fig.~\ref{fig:hubbard6x6} where we simulate the two-dimensional Fermi-Hubbard model in Ref.~\cite{alam2025programmable}, which was run on Google's superconducting Willow processor. The Hamiltonian is the spinful Fermi-Hubbard model on a $6\times 6$ lattice (72 qubits) with interaction strength $U$,
\begin{equation}
H=-\sum_{\langle i,j\rangle,\sigma}\bigl(e^{i\phi_{ij}}c^\dagger_{i\sigma}c_{j\sigma}+\mathrm{h.c.}\bigr)+U\sum_i n_{i\uparrow}n_{i\downarrow},
\label{eq:hubbard}
\end{equation}
where $c_{j\sigma}$ ($c^\dagger_{j\sigma}$) annihilates (creates) a fermion with spin $\sigma\in\{\uparrow,\downarrow\}$ at site $j$ and the number operator $n_{j\sigma}=c^\dagger_{j\sigma}c_{j\sigma}$ counts fermions of spin $\sigma$ at that site. 
The hopping strength is by convention set to one and we consider the highly interacting regime of $U=8$. The general case carries the so-called Peierls phases $\phi_{ij}$, for which we only consider the case of a flux $\pi$ through every plaquette. The initial state is the N\'eel state with one hole near the center of the lattice. 
For each target time $t$, the evolution is Trotterized into three second-order Trotter steps with step size $dt=t/3$. This makes early time dynamics mirror the continuous-time evolution, while later times near the final time of $t=1.2$ are heavily affected by Trotter error. The quantity estimated is the staggered magnetization $M_s(t)=\frac{1}{6^2}\sum_i(-1)^i\langle n_{i\uparrow}-n_{i\downarrow}\rangle$. App.~\ref{app:hubbard} gives the full setup.

Ref.~\cite{alam2025programmable} reports error-mitigated quantum device data for this setup alongside classical techniques such as MPS TDVP and Majorana propagation~\cite{miller2025simulation}. All methods disagreed with each other in the strongly interacting regime, and none could be considered converged.
Using Patchwork Propagation with support truncation and no closure, in Fig.~\ref{fig:hubbard6x6} we converge the simulation with patch sizes ranging up to $\ell=7$. 
We work in the Dirac (fermionic creation and annihilation) operator basis~\cite{naidu2026dirac}, where we use products of $\mathbb{I}$, $\mathbb{I}-2n$, $c^\dagger$ and $c$ on each mode as local basis elements. The moments of Dirac strings are expectation values such as $\langle c_i^\dagger c_j\rangle$. This allows us to natively tackle fermionic dynamics that would otherwise map to high-weight Pauli strings when mapped via, for example, the Jordan-Wigner transformation. 

The top panel of Fig.~\ref{fig:hubbard6x6} shows that, on an exactly verifiable $4\times4$ lattice (32 qubits), Patchwork Propagation converges to the exact circuit simulation as $\ell$ grows to 7 on the 2D lattice, reaching up to $4.0\times10^{9}$ stored moments. In App.~\ref{app:hubbard} we show that it converges accurately using approximately two orders of magnitude less memory for the same accuracy as Majorana propagation with small-coefficient truncation. This improvement is largely carried by the fact that Patchwork Propagation does not explicitly store the basis operators, which propagation algorithms do. While effective here, in more challenging cases, truncating missing moments is often not a viable strategy and loses significant features of the simulation. See, for example, Fig.~\ref{fig:qedma-floquet}, which can only be tackled with a closure.

\medskip

\paragraph*{\textbf{Conditional closure from overlapping patches.}}

Closures in our framework can be understood as modeling the action of the untracked environment onto the explicitly stored RDMs.
\textit{Conditional} closures compute the untracked, higher-order moments from the stored lower-order moments by assuming that the outcomes on either side of a patch overlap are independent once the outcomes on the overlap are known.

As a pedagogical example, consider again the moment update rule for Pauli rotation gates in Eq.~\eqref{eq:update}. Suppose we have hypothetical patches $A=\{1,2\}$ and $B=\{2,3\}$, and we want to update the moment of the Pauli string $P=X_1Z_2$, which is contained in patch $A$, under the action of the Pauli rotation $U=e^{-i\theta X_2Z_3/2}$, whose support extends outside $A$ to site $a=3$. The update requires the moment $m_Q$ of the Pauli string $Q = i(X_2Z_3)(X_1Z_2) = X_1Y_2Z_3$, which is not contained in either patch. The approach we use is to produce an estimate $\tilde{m}_Q$ of $m_Q$ from the moments stored in $A$ and $B$.

To construct the estimate $\tilde{m}_Q$, we view the missing moment as an average over measurement outcomes. Suppose we measure the Pauli factors of $Q$, that is, $X$ on qubit 1, $Y$ on qubit 2 and $Z$ on qubit 3, and write $x^{(i)}\in\{-1,1\}$ for the outcome on qubit $i$. The three measurements act on different qubits, so their outcomes follow a joint probability distribution $p(x^{(1)},x^{(2)},x^{(3)})$, and $m_Q$ is the average of the product of the outcomes under this distribution,
\begin{equation}
m_Q=\sum_{x^{(1)},x^{(2)},x^{(3)}=\pm1}
p(x^{(1)},x^{(2)},x^{(3)})\,x^{(1)}x^{(2)}x^{(3)}.
\label{eq:exact-moment}
\end{equation}
While we do not have direct access to $p$, we can compute its marginals $p_A$ and $p_B$ on $A$ and $B$, respectively. As an example, we have that
\begin{equation}
\begin{aligned}
p_A(x^{(1)},x^{(2)})=\tfrac14\bigl(&1+x^{(1)}m_{X_1}+x^{(2)}m_{Y_2}\\
&+x^{(1)}x^{(2)}m_{X_1Y_2}\bigr),
\end{aligned}
\label{eq:patch-distribution}
\end{equation}
and can compute $p_B(x^{(2)},x^{(3)})$ and the single-qubit outcome distributions analogously. Conditional closure sews these two patch distributions into an estimate $\tilde{p}$ of the joint distribution $p$ via 
\begin{equation}
\tilde{p}(x^{(1)},x^{(2)},x^{(3)})
=p_A(x^{(1)},x^{(2)})\,p_B(x^{(3)}\given x^{(2)}),
\label{eq:sewing}
\end{equation}
where we can compute the conditional distribution $p_B(x^{(3)}\given x^{(2)})=p_B(x^{(2)},x^{(3)})/p(x^{(2)})$, and $p(x^{(2)}) = \frac12(1 + x^{(2)}m_{Y_2})$ is the distribution of the outcome on qubit 2.
The one approximation here is that the conditional $p_B$ is not additionally conditioned on site $1$ (or, equivalently, that sites 1 and 3 are independent once the outcome on site 2 is known). This then yields our approximate moment using the closure via
\begin{equation}
\tilde{m}_Q=\sum_{x^{(1)},x^{(2)},x^{(3)}=\pm1}
\tilde{p}(x^{(1)},x^{(2)},x^{(3)})\,x^{(1)}x^{(2)}x^{(3)}.
\label{eq:sewing-moment}
\end{equation}

For ease of exposition, we described above an example where the conditioning region $C=A\cap B=\{2\}$ contains only one site. However, the patches can overlap on more sites, and the construction is then the same. Writing $a$ for the site where the support of the rotation extends outside patch $A$, and $x^{(A)}, x^{(B)}, x^{(C)}$ for the outcomes on $A, B, C$, respectively, the sewn distribution is
\begin{equation}
\tilde{p}(x^{(A)},x^{(a)})=p_A(x^{(A)})\,p_B(x^{(a)}\given x^{(C)}),
\label{eq:sewing-general}
\end{equation}
as described in App.~\ref{app:moment-closure}. More generally, $C$ denotes the selected conditioning region and can occupy part or all of $A\cap B$. A conditioning budget $k$ limits its size to $|C|\leq k$, with $O((k+1)2^k)$ operations per prediction. We use $k=3$ unless stated otherwise.

The accuracy of this reconstruction is controlled by the conditional mutual information (CMI) for the fixed Pauli measurement axes. Writing $\mathcal X^{(i)}$ for the random variable whose value is $x^{(i)}$, this is
\begin{equation}
\begin{aligned}
&I(\mathcal X^{(a)}:\mathcal X^{(A\setminus C)}\given\mathcal X^{(C)})\\
&\quad=\sum_{x^{(A)},x^{(a)}}p(x^{(A)},x^{(a)})\ln\frac{p(x^{(a)}\given x^{(A)})}{p(x^{(a)}\given x^{(C)})},
\end{aligned}
\label{eq:cmi}
\end{equation}
which measures how much the remaining outcomes in patch $A$ improve the prediction of the outcome on $a$ once those on $C$ are known. Vanishing CMI makes the sewn distribution in Eq.~\eqref{eq:sewing-general} exact. This conditional-independence principle underlies \emph{spatial Markovianity} in Markov chains and networks~\cite{leifer2008quantum,brown2012quantum}, with related roles in quantum recovery and local-state simulation (Appendix~\ref{app:spatial-markovianity-literature}). With exact input moments, Pinsker's inequality extends the guarantee to small but nonzero CMI,
\begin{equation}
|m_Q-\tilde{m}_Q|\le\sqrt{2I\bigl(\mathcal X^{(a)}:\mathcal X^{(A\setminus C)}\given\mathcal X^{(C)}\bigr)},
\label{eq:fresh}
\end{equation}
and in App.~\ref{cmi-app:appendix} we provide a bound on how these errors accumulate over successive gates.
Thus we see that we exploit spatial Markovianity as a simulation resource, allowing even significant unstored moments to be reconstructed accurately from small patches when their correlations are locally predictable.

\medskip

\paragraph*{\textbf{Tilted-field Ising case study.}}

We use the tilted-field Ising Floquet circuit of Ref.~\cite{leviatan2026resolving} to demonstrate \algfull{} with conditional closure and explore how different physical regimes favor different classical simulation methods across its dynamical phase diagram (Fig.~\ref{fig:qedma-floquet}). The setup was chosen in a way that both entanglement and magic grow strongly as a function of the circuit layers (also called Floquet cycles), while expectation values remain sizable and exhibit non-trivial features. 
The quantum circuits in question were Floquet cycles consisting of sub-layers of $R_X(\theta_x)$ and $R_Z(\theta_z)$ gates on every qubit, and $R_{ZZ}(\theta_{zz})$ gates on all edges, with angles $\theta_x=0.522$, $\theta_z=0.113$ and $\theta_{zz}=\pi/3$, respectively. The initial state is the all-zero state $\lvert 0\rangle^{\otimes n}$, and we estimate the magnetization $M(t)=\frac{1}{n}\sum_q\langle Z_q\rangle$ after every cycle. 

After approximately 10 cycles, by which point all tested classical methods in Ref.~\cite{leviatan2026resolving} required immense computational resources to keep up with the dynamics, the magnetization $M(t)$ relaxes toward a pre-thermal plateau and keeps oscillating due to finite-size effects. Tensor networks based on belief propagation would agree across bond dimensions up to about cycle 12 and then drift upward, and Pauli propagation deployed on a sizable proportion of the Fugaku supercomputer would not converge beyond cycle 8 and lose the late-time oscillations. Only the ibm\_boston superconducting quantum chip, with the help of error mitigation, could keep producing plausible expectation values and the expected oscillations. 

\begin{figure}[t]
    \centering
    \includegraphics{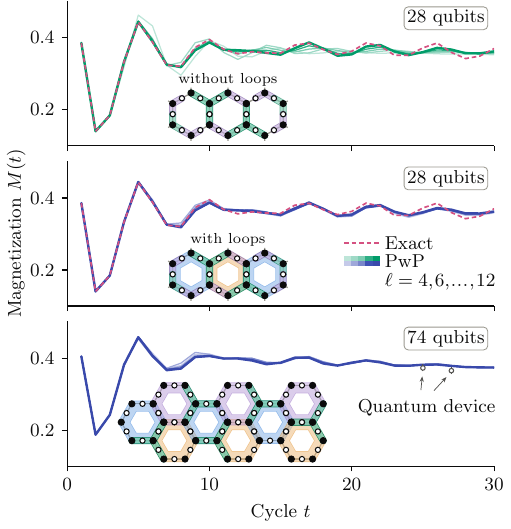}
    \caption{\textbf{Geometry-aware patches.} Magnetization $M(t)$ of the 28-qubit system from Patchwork Propagation without (top) and with (middle) the loops of the lattice as patches, at patch sizes $\ell=4,6,\ldots,12$, lighter for smaller $\ell$, with the exact dynamics (dashed). At $\ell=12$ the two supports coincide. Bottom: the 74-qubit system with loops, where only two error-mitigated hardware points exist~\cite{qedma_tracker} (circles).}
    \label{fig:patch28geometry}
\end{figure}

Patchwork Propagation equipped with conditional closure allows us to reproduce all expected features of the magnetization and the pre-thermal plateau for the 51-qubit case up to 30 cycles.  While we emphasize that our results are not exact, they clearly represent the highest-quality classical results for this system by any classical method so far. We then go beyond the 51-qubit problem highlighted in Ref.~\cite{leviatan2026resolving} and put forward our prediction for the analogous 74-qubit problem (bottom panel of Fig.~\ref{fig:patch28geometry}), for which only two points from the quantum device exist on the quantum advantage tracker~\cite{qedma_tracker}.

Interestingly, most of the accuracy for the 51-qubit setup is attainable with less than $2$GB of memory and in under 2 minutes on a laptop. This is because, understanding that the size-12 loops of the heavy-hex geometry of the circuit form an integral part of the physics, we hand-pick patches covering one loop each in addition to the usual connected sets of at most $\ell$ sites. As Fig.~\ref{fig:patch28geometry} shows, including the loops is the reason we recover the expected late-time oscillations in a 28-qubit variant of the problem using one to two orders of magnitude less memory (Fig.~\ref{fig:patch28ladders} in App.~\ref{app:patch28}). This underscores both the flexibility of our method and the importance of embracing knowledge of the system geometry. 

\begin{figure}[t]
    \centering
    \includegraphics[width=0.48\textwidth]{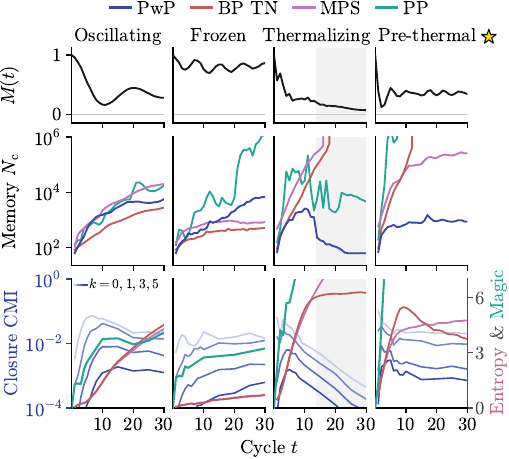}
    \caption{\textbf{Low spatial non-Markovianity despite growing entanglement and magic.}
Columns show representative regimes from Fig.~\ref{fig:qedma-floquet}(c), with the star marking the experimental field values.
Top: magnetization $M(t)$.
Middle: real-coefficient count $N_{\mathrm c}$ required to reach error $0.05$, interpolated from resource sweeps. The error is the root mean square over 261 local Pauli moments for Patchwork Propagation and the tensor-network methods (BP TN, MPS), and the absolute magnetization error for Pauli propagation (PP).
Bottom: mean measured closure CMI from exact states using six-qubit diagnostic patches and $k=0,1,3,5$ (blue, lighter for smaller $k$, logarithmic left axis). The right axis shows entanglement entropy across a $9|12$-qubit partition (pink), its BP TN estimate from the two cut-bond entropies (red), and stabilizer R\'enyi-2 magic of the evolved magnetization relative to its initial value (teal).
Gray shading marks `trivially thermal' cycles where the root mean square magnitude of the exact local moments falls below $0.1$.}
    \label{fig:regime-cuts}
\end{figure}

To understand how this performance depends on the dynamical regime, we extend the study beyond the experimental field values, relating the storage required by each method to spatial Markovianity, entanglement, and operator magic.
In Fig.~\ref{fig:qedma-floquet}(c), we depict an approximate phase diagram for the magnetization dynamics of this model in dependence of $h_x/J$ and $h_z/J$, which enter the angles for the Floquet evolution via $\theta_x=\pi h_x/(9J)$ and $\theta_z=\pi h_z/(9J)$ at fixed $\theta_{zz}=\pi/3$.
Broadly speaking, we can split the map into five phases: oscillating, frozen, thermalizing, pre-thermal, and thermal. Exemplary magnetization curves for all but the (effectively trivial) thermal one can be found in the top row of Fig.~\ref{fig:regime-cuts}. In the oscillating regime, the magnetization repeatedly rises and falls as spins flip, most notably near the resonance at $h_z/J=4$. Away from resonance, weak transverse fields induce few spin flips, so the system retains much of its initial magnetization. We call this the frozen regime. At stronger transverse fields, the magnetization relaxes toward zero. In the thermal regime, it has decayed to nearly zero within 20 cycles. Thermalizing trajectories are still relaxing after 30 cycles, whereas in the pre-thermal regime this relaxation stalls on a long-lived nonzero plateau. For more details see Appendix~\ref{app:floquet-regime-diagnostics}. 

To keep our study exactly verifiable, we consider two adjacent heavy-hex loops, totaling 21 qubits and simulate up to $t=30$ cycles. We then compare Patchwork Propagation, belief propagation tensor networks (BP TN) that take on the same two-loop geometry, matrix product states (MPS), and Pauli propagation (PP). It would be near-impossible to compare these methods in a perfectly fair way. To compare the methods and highlight general trends over implementation details, we estimate their computational cost by the number of ``terms'' each needs to store, i.e., the number of moments in \algshort, twice the number of complex tensor entries for BP TN and MPS, and the number of Pauli strings for Pauli Propagation. 

Fig.~\ref{fig:qedma-floquet}(c) displays the late-time error of Patchwork Propagation relative to those of PEPS contracted with belief propagation, Pauli propagation, and matrix product states across the dynamical phase diagram, at equal numbers of stored real coefficients.
The middle row of Fig.~\ref{fig:regime-cuts} shows the number of terms needed to reach an absolute error of $0.05$ at each cycle in each dynamical regime.
The bottom row compares entanglement, operator magic, and the measured CMI associated with closure.

In the oscillating and frozen regimes, the memory requirements mirror the buildup of correlations. At the oscillating point, the entanglement entropy grows steadily, the closure CMI builds up and then persists, and the memory $N_{\mathrm c}$ of all methods grows at a broadly similar pace (Fig.~\ref{fig:regime-cuts}). In the frozen regime, the entanglement entropy saturates and the memory of both tensor-network methods largely saturates. The closure CMI also remains small, but it keeps increasing along the trajectory, and the memory of Patchwork Propagation grows with it.

The thermalizing and pre-thermal regimes instead combine growing entanglement with persistent spatial Markovianity. At the thermalizing point, the entanglement entropy and thus the memory of the tensor-network methods rise steeply, whereas the closure CMI decreases and the memory of Patchwork Propagation shrinks. The sharp late-time drop also coincides with the decay of the local moments themselves, which makes the fixed absolute-error target almost trivial to achieve for Patchwork Propagation and Pauli Propagation. At the pre-thermal point, which corresponds to the experimental setup in Ref.~\cite{leviatan2026resolving}, the entanglement entropy and the memory of the tensor-network methods grow substantially, while the closure CMI remains small and the memory of Patchwork Propagation approximately saturates, explaining the simulation results in Fig.~\ref{fig:qedma-floquet}(b). 

These trends support spatial Markovianity, quantified by the closure CMI, as a resource for classical simulation that complements entanglement and magic.
It goes without saying that our comparison is not exhaustive. It does, however, imply that \umbrellas{} may be particularly adept at simulating thermalizing and pre-thermal dynamics. In the following we show that they enjoy accuracy guarantees for representing high temperature thermal states and support it with large-scale numerical evidence.

\medskip

\paragraph*{\textbf{Thermal simulation.}} 

The favorable performance of \algfull{} in thermalizing and prethermal regimes suggests a connection between equilibration and local predictability. Indeed, in App.~\ref{thermal-cmi:appendix} we show that, for Gibbs states of two-body Hamiltonians at sufficiently high temperature, the measured CMI decays exponentially with the separation between the target and the sites outside the conditioning region. That is, high-temperature thermal states are approximately spatially Markovian and so distant outcomes add little predictive information once the outcomes in a small local environment are known, enabling an efficient Markov cover state representation. Below we present results suggesting that \algfull{} can find such a Markov cover representation for Gibbs states $\rho_\beta\propto e^{-\beta H}$ of Hamiltonians $H$.

\begin{figure}[t]
    \centering
    \includegraphics{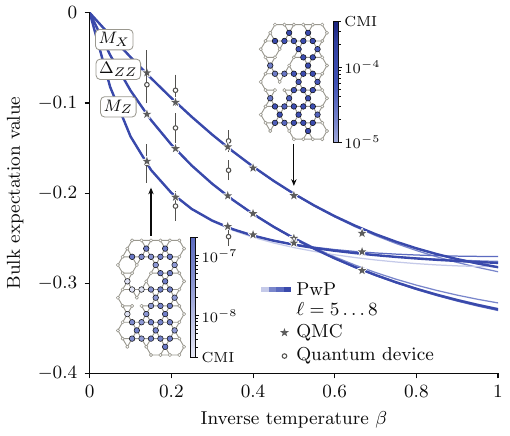}
    \caption{\textbf{Thermal states of the kagome Ising antiferromagnet on 79 sites.} Bulk magnetizations $M_X$ and $M_Z$ and triangle correlation $\Delta_{ZZ}$ against inverse temperature from Patchwork Propagation with patch sizes $\ell=5$ to 8, lighter for smaller $\ell$. The QMC values (stars) and error-mitigated hardware data (circles) are taken from Ref.~\cite{farrell2026preparing}. The insets show the measured CMI $I(A:B\given c)$ of $Z$ outcomes at every bulk site $c$, where $A$ and $B$ are the other two sites of each of the two triangles that meet at $c$, from Patchwork Propagation at $\ell=9$, each map on its own logarithmic color scale. Arrows mark the inverse temperatures of the maps, $\beta=0.15$ and 0.5. Sites with fewer than four neighbors are white.}
    \label{fig:kagome}
\end{figure}

As our example, we consider the antiferromagnetic tilted-field Ising model on a Kagome lattice with gaps studied in Ref.~\cite{farrell2026preparing} using a heavy-hex quantum device. The Hamiltonian on it reads
\begin{equation}
H=J\sum_{\langle i,j\rangle}Z_iZ_j+g_x\sum_iX_i+g_z\sum_iZ_i,
\label{eq:kagome}
\end{equation}
with $J=1$, $g_x=0.5$ and $g_z=2$. Ref.~\cite{farrell2026preparing} used the ibm\_boston device with 79 system qubits, coupled to 60 environment qubits that are repeatedly reset, to prepare approximate thermal states. At different inverse temperatures $\beta$, the authors estimated the states' energies and three local observables, each averaged over the ``bulk'' sites, which are the sites on the lattice that are not near one of the gaps relative to the full Kagome lattice. The geometry of the system can be viewed in the insets of Fig.~\ref{fig:kagome}, with the bulk sites additionally highlighted in blue. The estimated observables are the magnetizations $M_X$ and $M_Z$, the mean values of $\langle X_i\rangle$ and $\langle Z_i\rangle$, and the triangle correlation $\Delta_{ZZ}$, the mean of $\langle Z_iZ_j\rangle-\langle Z_i\rangle\langle Z_j\rangle$ over the three bonds of a triangle. Each prepared state was assigned an effective inverse temperature at which quantum Monte Carlo (QMC) simulations reproduced its energy. 

Here we prepare these Gibbs states via Patchwork Propagation on the same lattice as the quantum device, but using second-order imaginary-time Trotter steps of $d\beta=0.05$.
Starting from the maximally mixed (infinite temperature) state, we can apply Trotterized imaginary-time operations to inverse temperature $\beta$ in steps of $d\beta$. For a Pauli operator $G$ generating the operation $V=e^{-\tau G/2}$, which maps $\rho$ to $V\rho V/\operatorname{Tr}(V\rho V)$, the update of a Pauli moment $m_P$ reads
\begin{equation}
m_P'=\frac{1}{N}\begin{cases}
\cosh(\tau)\,m_P-\sinh(\tau)\,m_Q, & [P,G]=0,\\
m_P, & \{P,G\}=0.
\end{cases}
\label{eq:imaginary-update}
\end{equation}
Here $Q=GP$ is another Pauli operator and $N=\cosh\tau-\sinh\tau\,m_G$ is the normalization. This update rule mirrors that of Pauli and Majorana propagation, which have recently been presented in Refs.~\cite{rudolph2026thermal,gomez2026pauli}. The patches are all connected sets of up to $\ell$ sites on the system geometry and missing moments are closed on their three nearest sites.

Across the temperatures of the states prepared on the quantum device, Fig.~\ref{fig:kagome} shows that our simulations agree with each other far below the hardware error bars and broadly match the QMC values. At lower temperatures, the largest patch sizes appear to converge at $\beta=1$, using less than $8$GB of memory for the heaviest simulations, while interestingly deviating slightly from QMC. We suspect this to be due to a combination of QMC's Trotter error at the first-order imaginary-time step of $0.04$, as well as statistical uncertainty in the absence of reported error bars. Going beyond expectation values, we estimate the CMI $I(A:B\given c)$ between two adjacent triangles $A$ and $B$, conditioned on their connecting site $c$ (see insets in Fig.~\ref{fig:kagome}). This CMI stays small but grows by orders of magnitude as the temperature decreases, quantifying the ease with which Patchwork Propagation with closure can simulate high-temperature states, while highlighting the increasing difficulty for lower and lower temperatures.

\medskip

\paragraph*{\textbf{Discussion.}}

In this work, we have introduced \umbrellas{}, a family of classical simulation tools that evolve reduced states on overlapping patches in any local basis. When an operation requires a moment outside the stored patches, a closure estimates it from the retained moments. Spatial Markovianity, quantified through conditional mutual information, controls the accuracy of these predictions. \umbrellas{} appear particularly effective in prethermal and thermalizing dynamics~\cite{mori2018thermalization,weidinger2017floquet,else2017prethermal}, where measured CMI remains low while entanglement~\cite{nahum2017quantum,von2018operator} and magic~\cite{turkeshi2025magic,paviglianiti2024estimating} grow. We also prove exponential decay of measured CMI in high-temperature Gibbs states on general interaction graphs, providing a theoretical basis for thermal applications.

Related notions of spatial Markovianity have been explored in Markov networks~\cite{leifer2008quantum,poulin2011markov,brown2012quantum}, quantum recovery~\cite{hayden2004structure,fawzi2015quantum}, and local-state evolution~\cite{kvorning2022time,artiaco2024efficient}, as reviewed in Appendix~\ref{app:spatial-markovianity-literature}. However, our benchmarks suggest that the practical reach of spatial Markovianity as a resource for classical simulation has not been appreciated. In the tilted-field Ising experiment of Ref.~\cite{leviatan2026resolving}, supercomputing Pauli propagation and tensor network simulations failed to resolve the late-time oscillations. Our implementation, \algfull{}, recovers these oscillations in the 51-qubit system with resources largely available on a laptop. Beyond this example, we obtain converged Fermi-Hubbard dynamics in the strongly interacting regime of Ref.~\cite{alam2025programmable}, where other approaches disagreed, and prepare thermal states on the 79-site Kagome lattice of Ref.~\cite{farrell2026preparing} in agreement with quantum Monte Carlo results.

Compared to more established methods, \umbrellas{} offer several practical advantages. The patches covering the system can be derived from the connectivity of the circuit, from geometric structures identified as critical to the dynamics, and from the observables to be estimated after the evolution. This allows us to incorporate loops and arbitrary topologies in a way that tensor networks often cannot~\cite{schuch2007computational,tindall2023gauging,evenbly2026loop,gray2026tensor}. In contrast to propagation algorithms~\cite{rudolph2025pauli,beguvsic2024fast,miller2025simulation,d2025majorana}, Patchwork Propagation often requires lower resources in high-magic regimes and scales more favorably with the number of qubits because it does not store the basis operators alongside their moments. It can further be parallelized and distributed over several CPUs~\cite{broers2025scalable,rudolph2026pushing,miller2025simulation}, and likely GPUs.

More broadly, our work illustrates the positive role that quantum computers play in motivating and aiding the development of new approximate classical simulation methods. The experiments considered here posed concrete problems on which established methods struggled, and where quantum devices often supplied plausible data to compare against. Going forward, it appears that beyond-classical claims should also be tested against \umbrellas{}, and it remains less clear than before which quantum dynamics are fundamentally hard for all numerical tools limited by different resources at once. We are confident to have provided the scientific community with a capable tool to study quantum systems, and challenge and support upcoming quantum devices.

\medskip
\section*{Code Availability Statement}
The code used throughout this work is openly available as \texttt{PatchworkPropagation.jl} on GitHub~\cite{rudolph2026patchworkpropagation}. It is built on top of the open-source Julia libraries \texttt{PauliPropagation.jl}~\cite{rudolph2025pauli} and \texttt{MajoranaPropagation.jl}~\cite{d2025majorana}. 

\medskip

\section*{AI Usage Statement}
The authors acknowledge the use of generative AI tools (Claude, ChatGPT), in particular thanks to the ChatGPT for Academic Researchers program. They were used to iterate on early variants of the algorithmic proposal, implement high-performance code, search the literature, build understanding, and derive and format mathematical content. All AI-assisted content was reviewed, verified, and revised by the authors, who take full responsibility for the content of this work.

\makeatletter\def\@bibstyle{apsrev4-2-arxivurl}\makeatother
\bibliography{quantum,coderef}

\appendix
\onecolumngrid

\appendix
\onecolumngrid
\appendixcontents

\section{Algorithm overview}
\label{app:algorithm-overview}
\label{app:moment-closure}

\begin{figure*}[b]
    \centering
    \includegraphics[width=\textwidth]{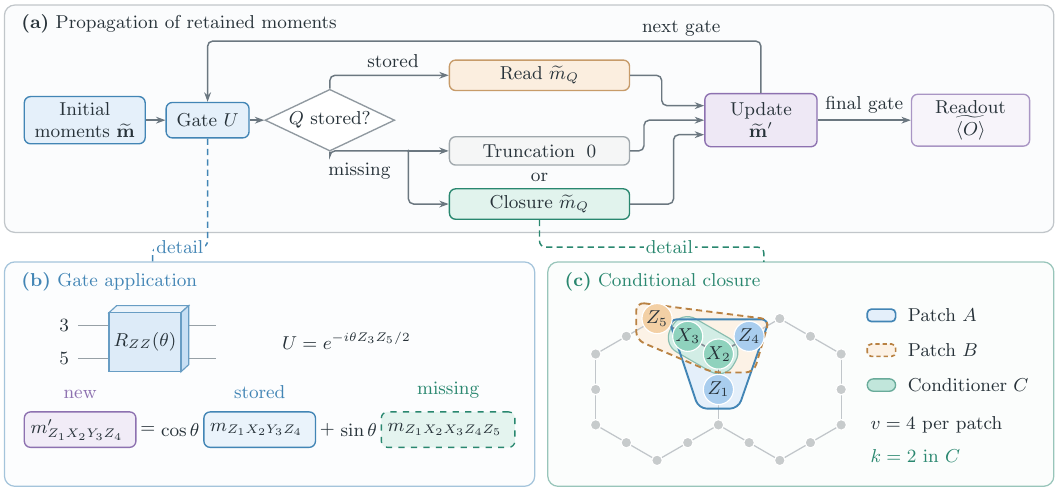}
    \caption{\textbf{Algorithm overview.}
 \textbf{(a)} The simulation initializes one moment per retained Pauli string in $\mathcal S$.
Each gate reads stored inputs with their Pauli signs and either truncates or predicts missing inputs.
All updates at a given gate use the same pre-gate moments, while we do not change the strings for which we store the moments.
After the final gate, observables are evaluated through Eq.~\eqref{eq:retained-readout}.
\textbf{(b)} The blue zoom link expands the gate box in (a).
For $U=e^{-i\theta Z_3Z_5/2}$, updating the retained moment of
$P=Z_1X_2Y_3Z_4$ requires the missing moment of
$Q=Z_1X_2X_3Z_4Z_5$.
\textbf{(c)} The green zoom link expands the conditional-closure box in (a).
The blue patch $A=\{1,2,3,4\}$ supplies the old-patch average, while the orange patch $B=\{2,3,4,5\}$ predicts the added $Z_5$ outcome from the $X_2$ and $X_3$ outcomes on $C=\{2,3\}$.
Each stored patch contains $v=4$ qubits, while the prediction uses $k=2$ conditioning sites.
The shared site 4 remains in the observable product but is not conditioned on.}
    \label{fig:algorithm-overview}
    \label{fig:algorithm-resources}
\end{figure*}

\algfull{} evolves a fixed collection of local moments and uses those moments to evaluate observables after the evolution. Figure~\ref{fig:algorithm-resources} summarizes the propagation loop and expands its gate and closure steps. We first specify the complete loop, then derive the conditional prediction used for missing moments. The error analysis is given in Appendix~\ref{cmi-app:appendix}.

\subsection{Initialization, moment storage, and applying a gate}
\label{alg-app:gate-loop}
\label{app:storage}

The simulation represents local state information through operator moments that specify the reduced density matrices (RDMs) of overlapping patches. The framework supports different operator bases, but this appendix focuses on the Pauli basis. We fix a family $\mathcal L$ of patches covering the qubits, each containing at most $v$ sites. For a patch $S$, let $\mathcal P(S)$ contain all products of $I,X,Y,Z$ on its qubits. The moments $m_P=\operatorname{Tr}(\rho P)$ specify its RDM through
\begin{equation}
\rho_S=\operatorname{Tr}_{\bar S}\rho=2^{-|S|}\sum_{P\in\mathcal P(S)}m_P P,
\label{alg-app:patch-rdm}
\end{equation}
where $\bar S$ is the complement of $S$. Thus the $4^{|S|}$ moments describe every observable confined to the patch.

Overlapping patches share moments, so the simulation stores each distinct moment only once. For example, patches $\{1,2\}$ and $\{2,3\}$ both contain $m_{X_2}$. We define the set of strings whose moments are stored and their moment vector by
\begin{equation}
\mathcal S=\bigcup_{S\in\mathcal L}\mathcal P(S),\qquad \mathbf m=(m_P)_{P\in\mathcal S}.
\label{alg-app:stored-moments}
\end{equation}
This collection specifies every patch RDM without duplicating shared moments.

\begin{figure}
    \centering
    \includegraphics{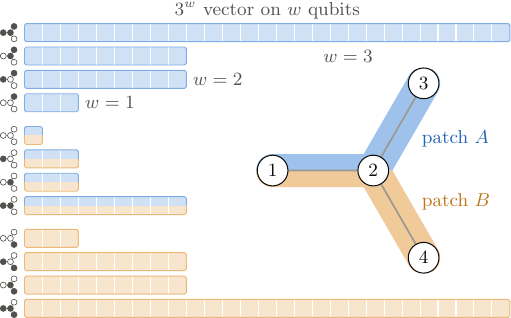}
    \caption{\textbf{Shared storage of two overlapping patches.} The patches $A=\{1,2,3\}$ (blue) and $B=\{1,2,4\}$ (orange) on a star of four qubits share qubits 1 and 2. Each row is the vector of moments of one subset of a patch, with a marker highlighting the affected sites on its left. The vector of a subset of $w$ qubits holds the moments of its $3^w$ Pauli strings of weight $w$, one for each combination of $X$, $Y$ or $Z$ Paulis on these qubits. The vectors of the four subsets of the overlap (both colors) are stored only once, and are either shared entirely or not at all between patches.}
    \label{fig:storage}
\end{figure}

In the implementation, we do not store all moments of one patch in one place and those of another patch in another place, but have the patches point to one shared, canonical storage of moments. 
Sticking to the Pauli basis here, a patch on $\ell$ qubits requires storage of $4^\ell$ moments, including the identity moment $m_I=1$. Those moments can further be partitioned into separate storages for weight $w=0, \dots, \ell$ operators on all combinations of sites making up the patch. ``Weight'' here refers to the number of non-identity Paulis in each full Pauli operator. Together, the storages of weight $w$ contain $\binom{\ell}{w}3^w$ moments, one for each choice of $w$ of the $\ell$ qubits and of $X$, $Y$ or $Z$ on each of them, which add up to $\sum_{w=0}^{\ell}\binom{\ell}{w}3^w=4^\ell$. Now we see that overlapping patches share such a weight-partitioned storage either entirely or not at all.
Figure~\ref{fig:storage} shows a small example with four qubits in a star around qubit 2, and the patches are $A=\{1,2,3\}$ and $B=\{1,2,4\}$. Each patch has eight subsets, and the four that lie in the overlap $\{1,2\}$ are shared. 

The simulation stores estimates $\tilde{\mathbf m}=(\tilde m_P)_{P\in\mathcal S}$, initialized from the input state $\rho_0$ as $\tilde m_P=m_P=\operatorname{Tr}(\rho_0P)$. Here tildes distinguish estimates (which can in certain limits be exact) from exact moments, a distinction left implicit in the main text. Each gate changes their moments (i.e., $\tilde m_P \rightarrow \tilde m_P'$) while not changing which strings we store the moments of (i.e., $P\in\mathcal S$ remains fixed).

The framework propagates these moments through evolutions decomposed into local gates or maps, including unitary circuits, quantum channels, and imaginary-time evolution. In this appendix, we focus on an ordered circuit of one-qubit and two-qubit Pauli rotations $U_j=e^{-i\theta_jG_j/2}$. A retained moment is unchanged when $P$ commutes with $G_j$. Otherwise, the update takes the form
\begin{equation}
\tilde m'_P=\cos\theta_j\,\tilde m_P+\sin\theta_j\,\tilde m_Q.
\label{alg-app:gate-update}
\end{equation}
The partner $Q=iG_jP$ is a Pauli string up to an overall sign $s\in\{-1,1\}$, and we store the moments of unsigned Pauli strings only. The sign passes directly to the moment, $\tilde m_{sP}=s\tilde m_P$, so it suffices to obtain the moment of the unsigned string of $Q$. If this string belongs to $\mathcal S$, its stored estimate is the value that enters Eq.~\eqref{alg-app:gate-update} with the sine prefactor. Otherwise, the moment is missing. Support truncation then sets it to zero, $\tilde m_Q=0$, while conditional closure predicts it from the current pre-gate moments. In either case, the sign is applied once at the end, to the moment that was read or predicted. Thus, the closure makes the same conditioning choices for either sign.

Each anticommuting $P$ maps to \textit{exactly} one $Q$ under a Pauli rotation, and vice versa. This means when we apply a gate to a set of $P \in \mathcal{S}$, there are no attempts from several operators $P$ to estimate the moment of the same $Q$ via the closure (i.e., there is no risk of inconsistencies). In this work, we apply only 1- or 2-site gates, meaning that the Pauli weight can only increase by at most one, so $Q$ can only carry a new Pauli on at most one site. We call that site $a$, and then select 
up to $k$ closest admissible sites to $a$ among the remaining nonidentity sites of $Q$ to condition on (usually $k=3$ in our numerical implementations). A candidate is included only if it and the previously selected sites fit with $a$ inside a retained patch. We note that this choice slightly deviates from the simplified description throughout the manuscript, as it is an implementation choice. Similarly, when employing multi-qubit gates, where more than one site can flip from an identity to another Pauli, or when employing general gates with many-to-one transfer maps, one can either canonicalize the update to remain unique per $Q$, or one accepts that two or more operators, such as $P$ and $P'$, estimate their respective versions of $Q$ in different ways.

All updates at a gate use the same pre-gate moments. The new values therefore go into separate storage and replace the old values only after all affected moments have been updated. A missing moment is evaluated only to supply the current update and is not added to $\mathcal S$. Repeating this procedure processes the circuit in forward order without retaining an expanding collection of intermediate strings. An overview of the full algorithm is provided in Fig.~\ref{fig:algorithm-overview}.

\subsection{A three-qubit closure update}
\label{cmi-app:example}

Let us start by using a three-qubit example to illustrate how we use closure to estimate missing moments when applying a gate. Suppose the patches $\{1,2\}$ and $\{2,3\}$ are retained and their pre-gate moments are known exactly. For the gate $U=e^{-i\theta Z_2Y_3/2}$, the retained string $P=Z_1Y_2$ has the missing partner $i(Z_2Y_3)P=Z_1X_2Y_3$. Its exact update is therefore
\begin{equation}
m'_{Z_1Y_2}=\cos\theta\,m_{Z_1Y_2}+\sin\theta\,m_{Z_1X_2Y_3}.
\label{eq:manuel-gate}
\end{equation}
The first input is stored, but neither patch contains the three-qubit moment. Closure estimates this missing input using the two available patches.

The missing moment is the average product of the outcomes of measuring $Z_1$, $X_2$, and $Y_3$. These measurements act on distinct qubits and commute, so their outcomes have a classical joint distribution $p(z_1,x_2,y_3)$. We denote the random outcomes by $\mathcal X^{(1)},\mathcal X^{(2)},\mathcal X^{(3)}$. Their possible values are $z_1,x_2,y_3\in\{-1,1\}$. As sketched in Fig.~\ref{cmi-app:patch-figure}(a), for this example we will suppose the stored patches are $A=\{1,2\}$ and $B=\{2,3\}$. The added site is $a=3$, the conditioner is $C=\{2\}$, and qubit 1 remains in the old-patch average.
The missing moment can therefore be written as
\begin{equation}
m_{Z_1X_2Y_3}=\sum_{z_1,x_2,y_3=\pm1}z_1x_2y_3\,p(z_1,x_2,y_3).
\label{eq:manuel-exact-moment}
\end{equation}

Closure approximates the full distribution $p(z_1,x_2,y_3)$ by sewing together the local distributions determined by the stored patch moments. Let $p_{12}$ and $p_{23}$ denote the distributions on patches $\{1,2\}$ and $\{2,3\}$, respectively, and let $p_2$ denote their shared marginal on qubit 2. To motivate the construction, we first write the full distribution exactly as
\begin{equation}
p(z_1,x_2,y_3)=p_{12}(z_1,x_2)\,p(y_3\mid z_1,x_2).
\end{equation}
The first factor is available from the moments stored on patch $\{1,2\}$. However, the second factor predicts the outcome on qubit 3 using both other outcomes. For $p_{12}(z_1,x_2)>0$, it is
\begin{equation}
p(y_3\mid z_1,x_2)=\frac{p(z_1,x_2,y_3)}{p_{12}(z_1,x_2)},
\end{equation}
which requires the unavailable three-qubit distribution.
Closure replaces this unavailable prediction by one conditioned only on the shared outcome $x_2$. That is, we replace $p(y_3\mid z_1,x_2)$ by $p(y_3\mid x_2)$, which is determined by patch $\{2,3\}$. The resulting sewn distribution is
\begin{equation}
\widetilde p(z_1,x_2,y_3):=p_{12}(z_1,x_2)\,p(y_3\mid x_2)=\frac{p_{12}(z_1,x_2)\,p_{23}(x_2,y_3)}{p_2(x_2)},
\label{eq:manuel-sewing}
\end{equation}
where for $p_2(x_2)=0$, we set $\widetilde p(z_1,x_2,y_3)=0$, since that conditioning outcome never occurs. The approximation therefore treats the outcomes on qubits 1 and 3 as independent once the outcome on qubit 2 is known.

Substituting the sewn distribution into the target average gives a product of conditional means. Writing $\mathbb E[\cdot\mid x_2]$ for an average conditioned on $\mathcal X^{(2)}=x_2$, we obtain
\begin{equation}
\tilde m_{Z_1X_2Y_3}=\sum_{z_1,x_2,y_3=\pm1}z_1x_2y_3\,\widetilde p(z_1,x_2,y_3)=\sum_{\substack{x_2=\pm1\\p_2(x_2)>0}}p_2(x_2)\,x_2\,\mathbb E[\mathcal X^{(1)}\mid x_2]\,\mathbb E[\mathcal X^{(3)}\mid x_2].
\label{eq:manuel-prediction}
\end{equation}
Thus we again see that closure assumes that, once $x_2$ is known, the outcomes $\mathcal X^{(1)}$ and $\mathcal X^{(3)}$ are independent (i.e., the average of their product is the product of their averages).

This prediction can now be rewritten entirely in terms of stored moments using $p_2(x_2)=\tfrac12\bigl(1+x_2m_{X_2}\bigr)$ and
\begin{equation}
\begin{aligned}
p_{12}(z_1,x_2)&=\tfrac14\bigl(1+z_1m_{Z_1}+x_2m_{X_2}+z_1x_2m_{Z_1X_2}\bigr),\\
p_{23}(x_2,y_3)&=\tfrac14\bigl(1+x_2m_{X_2}+y_3m_{Y_3}+x_2y_3m_{X_2Y_3}\bigr) 
\end{aligned}
\label{eq:manuel-joint}
\end{equation}
to give
\begin{equation}
\tilde m_{Z_1X_2Y_3}=\frac{(m_{Z_1X_2}+m_{Z_1})(m_{Y_3}+m_{X_2Y_3})}{2(1+m_{X_2})}+\frac{(m_{Z_1X_2}-m_{Z_1})(m_{Y_3}-m_{X_2Y_3})}{2(1-m_{X_2})}.
\label{eq:manuel-ratio}
\end{equation}
The two terms correspond to $x_2=+1$ and $x_2=-1$ and one of them is just omitted if its denominator is zero.
Substituting this prediction into the gate equation completes the update using only stored moments,
\begin{equation}
\tilde m'_{Z_1Y_2}=\cos\theta\,m_{Z_1Y_2}+\sin\theta\,\tilde m_{Z_1X_2Y_3}.
\label{eq:manuel-closed-update-direct}
\end{equation}
Crucially, this rule supplies this update without the missing three-qubit moment ever being added to the stored representation. \\

\paragraph*{Separating the contributions of the two patches.} To prepare for the general closure rule, we now separate the contributions of the two patches for each conditioning outcome. A reader just interested in the intuition for closure and not a closed form expression for the general update rule can skip this.

A \textit{conditioning group} consists of all possible measurement results that share the same outcome on the conditioning qubit. Here we write $c=x_2$, so the group $c=+1$ contains all results $(z_1,+1,y_3)$, while the group $c=-1$ contains all results $(z_1,-1,y_3)$.
Equation~\eqref{eq:manuel-prediction} expresses the closure prediction as a sum over these conditioning groups. Within each group, the old patch supplies the contribution of the retained product, while the prediction patch supplies the mean added outcome. Identifying these two factors gives
\begin{equation}
\tilde m_{Z_1X_2Y_3}
=\sum_{\substack{c=\pm1\\p_2(c)>0}}
\underbrace{p_2(c)\,c\,\mathbb E[\mathcal X^{(1)}\mid\mathcal X^{(2)}=c]}_{\substack{a_c\\\text{(old-patch contribution)}}}
\underbrace{\mathbb E[\mathcal X^{(3)}\mid\mathcal X^{(2)}=c]}_{\substack{b_c\\\text{(conditional prediction)}}}
=\sum_{\substack{c=\pm1\\p_2(c)>0}}a_cb_c.
\label{eq:manuel-group-factors}
\end{equation}
The factor $a_c$ is determined by the old patch $A$. Within the group labeled by $c$, the retained product $\mathcal X^{(1)}\mathcal X^{(2)}$ takes the value $z_1c$. Averaging this product with the joint probabilities on the old patch gives
\begin{equation}
a_c:=\sum_{z_1=\pm1}z_1c\,p_{12}(z_1,c)=\frac{m_{Z_1X_2}+c\,m_{Z_1}}2.
\label{eq:manuel-old-contribution}
\end{equation}
The factor $b_c$ is determined by the prediction patch $B$. This conditional mean averages the two possible $Y_3$ outcomes, $y_3=\pm1$, using their probabilities conditioned on the $X_2$ outcome being $c$. For $p_2(c)>0$,
\begin{equation}
b_c:=\mathbb E[\mathcal X^{(3)}\mid\mathcal X^{(2)}=c]=\sum_{y_3=\pm1}y_3\,p(y_3\mid c)=\frac{m_{Y_3}+c\,m_{X_2Y_3}}{1+c\,m_{X_2}}.
\label{eq:manuel-conditional-mean}
\end{equation}
Thus $b_c$ is the conditional probability of the added outcome being $+1$ minus its conditional probability of being $-1$. Groups with $p_2(c)=0$ have $a_c=0$, and we set $b_c=0$ for those groups.
Both factors can therefore be evaluated from stored moments using the patch distributions in Eq.~\eqref{eq:manuel-joint}. Substituting Eqs.~\eqref{eq:manuel-old-contribution} and~\eqref{eq:manuel-conditional-mean} into Eq.~\eqref{eq:manuel-group-factors} and expanding the two terms recovers the prediction in Eq.~\eqref{eq:manuel-ratio}. This grouped form will be our starting point for deriving the general closure update rule. \\

\subsection{Conditional closure for a general query}
\label{cmi-app:general}

\medskip

\paragraph*{Notation for the general case.}

\begin{figure}[t]
\centering
\includegraphics[width=0.85\linewidth]{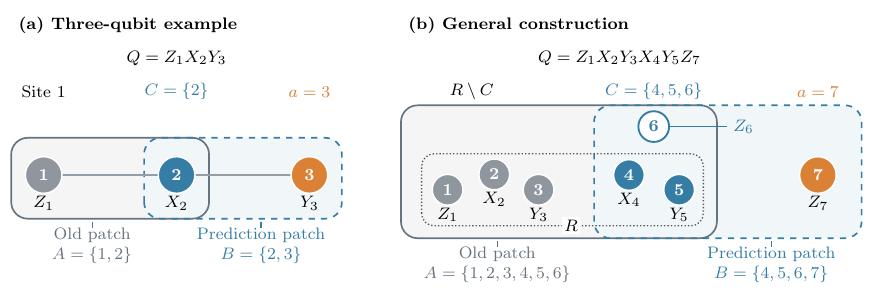}
\caption{\textbf{Conditional prediction from two stored patches.}
(a) The stored patches $A=\{1,2\}$ and $B=\{2,3\}$ supply the prediction of the missing moment $Z_1X_2Y_3$. Qubit 2 conditions the prediction of the added site $a=3$, while qubit 1 still enters the old-patch average in Eq.~\eqref{eq:manuel-prediction}.
(b) The query $Q=Z_1X_2Y_3X_4Y_5Z_7$ adds qubit $a=7$ to the retained support $R=\{1,2,3,4,5\}$, marked by the dotted contour. The stored patches are $A=\{1,2,3,4,5,6\}$ and $B=\{4,5,6,7\}$. The blue conditioning region $C=\{4,5,6\}$ supplies the outcomes of measuring $X_4$, $Y_5$, and $Z_6$. Filled blue sites 4 and 5 also enter the observable product. Hollow blue site 6 supplies conditioning information only, since $Q$ acts as the identity there.}
\label{cmi-app:patch-figure}
\end{figure}

The general construction still predicts one added qubit from a stored patch, but the conditioning group can now be specified by several outcomes. For a retained string $P$, the missing string in a gate update is $Q=iG_jP$. We write $Q=sP_R\sigma_a$, where $s\in\{-1,1\}$ is its overall Pauli sign, $P_R$ is a retained product with nonidentity support $R$, and $\sigma_a$ acts on one added qubit $a\notin R$. 
Figure~\ref{cmi-app:patch-figure}(b) illustrates a query that arises, for example, when a gate with Pauli generator $G_j=Z_4Z_7$ updates the retained string $P=Z_1X_2Y_3Y_4Y_5$. The missing partner is
\begin{equation}
Q=iG_jP=Z_1X_2Y_3X_4Y_5Z_7=P_RZ_7,\qquad P_R=Z_1X_2Y_3X_4Y_5.
\end{equation}
Here $R=\{1,2,3,4,5\}$, the added site is $a=7$, and $s=1$. This extends the three-qubit example, where the retained factor was $Z_1X_2$ and the added factor was $Y_3$.

The stored patches determine which outcomes can condition the prediction. The old patch $A$ must contain $R\cup C$, while the prediction patch $B$ must contain $C\cup\{a\}$. In Fig.~\ref{cmi-app:patch-figure}(b), we take
\begin{equation}
A=\{1,2,3,4,5,6\},\qquad B=\{4,5,6,7\},\qquad C=\{4,5,6\}.
\end{equation}
The three blue qubits therefore condition the prediction of the orange qubit 7. More generally, the conditioning region $C$ excludes the added site $a$ and can occupy part or all of the patch overlap $A\cap B$. Figure~\ref{cmi-app:patch-figure}(b) uses the full overlap, including a site where $Q$ acts as the identity, whereas Fig.~\ref{fig:algorithm-overview}(c) conditions on only part of the overlap.

The conditioning axes specify which Pauli outcomes are used on the blue qubits. On $C\cap R$, these observables must match the corresponding factors of $Q$. Thus qubits 4 and 5 supply the outcomes of measuring $X_4$ and $Y_5$. The hollow blue qubit 6 belongs to $C\setminus R$, as $Q$ acts as the identity there. We choose $Z_6$ to supply an additional conditioning outcome, which does not enter the observable product. These choices depend only on the query and patch geometry and can be fixed before propagation.

A conditioning group now fixes all outcomes on conditioning qubits. That is, for the example in Fig.~\ref{cmi-app:patch-figure}(b) the configuration $c=(c_4,c_5,c_6)$ specifies the outcomes of measuring $X_4$, $Y_5$, and $Z_6$, respectively.
The group labeled by $c$ contains all results with $\mathcal X^{(C)}=c$, where $\mathcal X^{(C)}=(\mathcal X^{(i)})_{i\in C}$.

To compute the probability of a conditioning group from stored moments, we will need products of the signs specifying that group. For a subset $T\subseteq C$, we write $\chi_T(c)=\prod_{i\in T}c_i$, with $\chi_\varnothing(c)=1$. In the three-qubit example, the only subsets were $\varnothing$ and $\{2\}$, giving the products $1$ and $c$. For the illustrated region $C=\{4,5,6\}$, the subsets are
\[
T\in\{\varnothing,\{4\},\{5\},\{6\},\{4,5\},\{4,6\},\{5,6\},\{4,5,6\}\},
\]
giving the products $1,c_4,c_5,c_6,c_4c_5,c_4c_6,c_5c_6,c_4c_5c_6$, respectively. The corresponding Pauli product $P_T$ contains the selected conditioning Paulis on $T$, with $P_\varnothing=I$. Thus the earlier example had $P_{\{2\}}=X_2$, whereas choosing $T=\{4,6\}$ in Fig.~\ref{cmi-app:patch-figure}(b) gives
\begin{equation}
\chi_{\{4,6\}}(c)=c_4c_6,\qquad P_{\{4,6\}}=X_4Z_6.
\end{equation}

The retained outcome product contains precisely the nonidentity sites of $P_R$. In the three-qubit example, this was $\mathcal X^{(1)}\mathcal X^{(2)}$, associated with $P_R=Z_1X_2$. For the five-site retained factor in Fig.~\ref{cmi-app:patch-figure}(b), we instead have
\begin{equation}
\prod_{i\in R}\mathcal X^{(i)}=\mathcal X^{(1)}\mathcal X^{(2)}\mathcal X^{(3)}\mathcal X^{(4)}\mathcal X^{(5)}.
\end{equation}
Thus the outcome on qubit 6 enters the conditioning configuration but not the retained product.

\medskip

\paragraph*{Derivation.}

Our starting point is the grouped prediction in Eq.~\eqref{eq:manuel-group-factors}, now summed over all conditioning configurations on $C$. As before, $a_c$ is the old patch's contribution to the retained product, while $b_c$ is the prediction patch's mean added outcome within that group. Assuming exact pre-gate moments, the general prediction therefore has the form
\begin{equation}
\tilde m_Q=s\sum_{c\in\{-1,1\}^C}a_cb_c.
\label{cmi-app:group-prediction}
\end{equation}

To compute each group's contribution, we first isolate the measurement results belonging to that group. The factor $(1+c_i\mathcal X^{(i)})/2$ equals one when $\mathcal X^{(i)}=c_i$ and zero otherwise. Multiplying these factors over the conditioning sites gives the indicator of group $c$,
\begin{equation}
1_{\{\mathcal X^{(C)}=c\}}=2^{-|C|}\prod_{i\in C}(1+c_i\mathcal X^{(i)})=2^{-|C|}\sum_{T\subseteq C}\chi_T(c)\prod_{i\in T}\mathcal X^{(i)}.
\label{cmi-app:group-indicator}
\end{equation}

The old-patch contribution $a_c$ generalizes Eq.~\eqref{eq:manuel-old-contribution}. For a group with $\Pr(\mathcal X^{(C)}=c)>0$, it is the group's probability multiplied by the conditional mean of the retained product,
\[
a_c=\Pr(\mathcal X^{(C)}=c)\,\mathbb E\!\left[\prod_{i\in R}\mathcal X^{(i)}\,\middle|\,\mathcal X^{(C)}=c\right].
\]
Equivalently, multiplying the group indicator by the retained outcome product and averaging gives
\begin{equation}
\begin{aligned}
a_c
&=\mathbb E\!\left[\left(\prod_{i\in R}\mathcal X^{(i)}\right)1_{\{\mathcal X^{(C)}=c\}}\right] =2^{-|C|}\sum_{T\subseteq C}\chi_T(c)\,\mathbb E\!\left[\left(\prod_{i\in R}\mathcal X^{(i)}\right)\left(\prod_{i\in T}\mathcal X^{(i)}\right)\right]
=2^{-|C|}\sum_{T\subseteq C}\chi_T(c)m_{P_RP_T}.
\end{aligned}
\label{cmi-app:a-transform}
\end{equation}
The final equality identifies the average product of measurement outcomes with the corresponding Pauli moment $m_{P_RP_T}$. Every moment in this sum is stored because $P_RP_T$ lies inside the old patch.

The prediction-patch factor $b_c$ is the conditional mean of the added outcome, generalizing Eq.~\eqref{eq:manuel-conditional-mean}. Within a group of positive probability, it averages the two possible added outcomes using their conditional probabilities,
\[
b_c=\sum_{x^{(a)}=\pm1}x^{(a)}\,p(x^{(a)}\mid c).
\]
Writing each conditional probability as a joint probability divided by the group probability, then using the same indicator expansion, gives
\begin{equation}
b_c=\frac{\mathbb E[\mathcal X^{(a)}1_{\{\mathcal X^{(C)}=c\}}]}{\Pr(\mathcal X^{(C)}=c)}=\frac{\sum_{T\subseteq C}\chi_T(c)\,\mathbb E\!\left[\mathcal X^{(a)}\prod_{i\in T}\mathcal X^{(i)}\right]}{\sum_{T\subseteq C}\chi_T(c)\,\mathbb E\!\left[\prod_{i\in T}\mathcal X^{(i)}\right]}=\frac{\sum_{T\subseteq C}\chi_T(c)m_{\sigma_aP_T}}{\sum_{T\subseteq C}\chi_T(c)m_{P_T}}.
\label{cmi-app:conditional-mean}
\end{equation}
All moments in this ratio lie inside the prediction patch, which contains $C\cup\{a\}$. We again set $b_c=0$ for groups of zero probability. Such groups also have $a_c=0$ and contribute nothing to the prediction.

During propagation, errors in the stored moments can make the conditional ratio fall outside $[-1,1]$ or give a nonpositive denominator. We therefore clip the predicted mean to $[-1,1]$ when the denominator is positive and set it to zero otherwise. Writing $b_c(\tilde{\mathbf m})$ for the ratio in Eq.~\eqref{cmi-app:conditional-mean} evaluated using the current moment estimates, the numerical rule is
\begin{equation}
\tilde b_c=
\begin{cases}
\operatorname{clip}\bigl(b_c(\tilde{\mathbf m}),-1,1\bigr),
&\text{if the denominator is positive},\\
0,&\text{otherwise},
\end{cases}
\label{cmi-app:bounded}
\end{equation}
where $\operatorname{clip}(z,-1,1)=\max(-1,\min(1,z))$. This keeps the associated conditional probabilities $(1\pm\tilde b_c)/2$ between zero and one. The rule agrees with the conditional mean on exact physical data, but does not enforce positivity of the approximate patch states.

The two patches now supply the inputs to the gate update. The old-patch contribution $\tilde a_c$ follows from Eq.~\eqref{cmi-app:a-transform} evaluated on the stored estimates, and Eq.~\eqref{cmi-app:bounded} gives the conditional mean $\tilde b_c$. Substituting their grouped prediction into the gate rule gives
\begin{equation}
\tilde m'_P=\cos\theta_j\,\tilde m_P+s\sin\theta_j\sum_{c\in\{-1,1\}^C}\tilde a_c\tilde b_c, 
\label{eq:closed-moment-update}
\end{equation}
where the sum runs over $2^{|C|}$ groups in general.

The sums needed for the old-patch contributions $\tilde a_c$ and conditional means $\tilde b_c$ can be evaluated jointly using $|C|$ stages of pairwise additions and subtractions on $2^{|C|}$ entries. Including the conditional ratios and final sum in Eq.~\eqref{eq:closed-moment-update}, each missing-moment prediction therefore requires $O((|C|+1)2^{|C|})$ operations and $O(2^{|C|})$ temporary values, assuming the required moment indices are precomputed. With a conditioning budget $k$, the restriction $|C|\le k$ gives the stated worst-case cost $O((k+1)2^k)$ per prediction.

\section{Conditional prediction errors and their propagation}
\label{cmi-app:appendix}

This appendix derives a CMI-based error bound for conditional Pauli closure and follows its effect through a circuit.

\subsection{A short primer on conditional mutual information}
\label{cmi-app:entropy-primer}

The three-qubit example discussed in the main text and Appendix~\ref{app:moment-closure} predicts the outcome on qubit 3 from the outcome on qubit 2, without additionally conditioning on qubit 1. Conditional mutual information measures how much predictive information this replacement discards. We use the same outcomes $\mathcal X^{(1)},\mathcal X^{(2)},\mathcal X^{(3)}$ as in Appendix~\ref{app:moment-closure}, associated with measuring $Z_1$, $X_2$, and $Y_3$, respectively.

The entropy of the added outcome measures how uncertain that outcome is before any other outcomes are known. Writing $p(y_3)$ for its probability distribution, the Shannon entropy is
\begin{equation}
H(\mathcal X^{(3)})=-\sum_{y_3=\pm1}p(y_3)\log p(y_3).
\label{cmi-app:entropy}
\end{equation}
We use natural logarithms and set $0\log0=0$ so a certain outcome has zero entropy, while two equally likely outcomes have entropy $\log2$.

Conditional entropy measures the uncertainty remaining after the conditioning outcome is known. For each outcome $x_2$, we compute the entropy of $p(y_3\mid x_2)$ and average over how often that conditioning outcome occurs,
\begin{equation}
H(\mathcal X^{(3)}\mid\mathcal X^{(2)})=-\sum_{\substack{x_2=\pm1\\p_2(x_2)>0}}p_2(x_2)\sum_{y_3=\pm1}p(y_3\mid x_2)\log p(y_3\mid x_2).
\label{cmi-app:conditional-entropy}
\end{equation}
Similarly, $H(\mathcal X^{(3)}\mid\mathcal X^{(1)},\mathcal X^{(2)})$ measures the uncertainty remaining when both $z_1$ and $x_2$ are known.

Conditional mutual information measures how much learning the outcome on qubit 1 further reduces this uncertainty once the outcome on qubit 2 is known. Equivalently, it quantifies the correlations between the outcomes on qubits 1 and 3 that remain after conditioning on the outcome on qubit 2. It is defined as
\begin{equation}
I(\mathcal X^{(3)}:\mathcal X^{(1)}\mid\mathcal X^{(2)})=H(\mathcal X^{(3)}\mid\mathcal X^{(2)})-H(\mathcal X^{(3)}\mid\mathcal X^{(1)},\mathcal X^{(2)})=\sum_{z_1,x_2,y_3=\pm1}p(z_1,x_2,y_3)\ln\frac{p(y_3\mid z_1,x_2)}{p(y_3\mid x_2)}.
\label{cmi-app:cmi-entropy}
\end{equation}
This quantity is nonnegative. It vanishes exactly when $p(y_3\mid z_1,x_2)=p(y_3\mid x_2)$ for every $(z_1,x_2)$ of positive probability. That is, it vanishes when knowing the outcome on qubit 1 does not improve the prediction once the outcome on qubit 2 is known. This is conditional independence, and it makes the replacement used by closure exact.

Conditional independence can coexist with strong ordinary correlations. For example, suppose all three outcomes have the same value, which is equally likely to be $+1$ or $-1$. The outcomes on qubits 1 and 3 are perfectly correlated, but the outcome on qubit 2 already reveals their shared value. Learning the outcome on qubit 1 adds no information, so their conditional mutual information is zero. \\

Extending this conditional-independence principle from three outcomes to an entire sequence or graph leads to the familiar notions of Markov chains and Markov networks. For fixed measurement axes, outcomes along a chain form a \emph{Markov chain} when, at every site, knowing the immediately preceding outcome makes all earlier outcomes irrelevant to predicting the next one. The full distribution can then be reconstructed sequentially from sewing together the first-outcome distribution and the nearest-neighbor conditional probabilities. These quantities are available from adjacent two-qubit patches, and our three-qubit sewing example is one step of this exact reconstruction.

Markov networks express the corresponding conditional-independence property on general graphs. A region $C$ is a \emph{separator} between two other regions if every path connecting them passes through $C$. This geometric separation does not by itself imply that the outcomes are conditionally independent. A distribution forms a \emph{Markov network} when, for every pair of disjoint regions and every separating region, the outcomes in the two regions are conditionally independent given the outcomes on the separator~\cite{leifer2008quantum,brown2012quantum}. \\

For our closure rule, the relevant conditional dependence concerns the regions identified in Fig.~\ref{cmi-app:patch-figure}(b). The added site is $a$, the conditioning region is $C$, and the remaining sites of the retained product form $R\setminus C$. The conditional mutual information for this prediction is
\begin{equation}
I(\mathcal X^{(a)}:\mathcal X^{(R\setminus C)}\mid\mathcal X^{(C)})=H(\mathcal X^{(a)}\mid\mathcal X^{(C)})-H(\mathcal X^{(a)}\mid\mathcal X^{(R\cup C)})=\sum_{x^{(a)},x^{(R\cup C)}}p(x^{(a)},x^{(R\cup C)})\ln\frac{p(x^{(a)}\mid x^{(R\cup C)})}{p(x^{(a)}\mid x^{(C)})}.
\label{cmi-app:general-cmi}
\end{equation}
It measures how much the remaining old outcomes improve the prediction of the added outcome once the conditioning outcomes are known. If the measured distribution is a Markov network and $C$ separates $a$ from $R\setminus C$, this quantity vanishes.

\subsection{CMI bounds the error introduced by one prediction}
\label{cmi-app:fresh-proof}

To bound the error of the three-qubit prediction, we compare the true outcome distribution with its sewn reconstruction. We assume that the stored pre-gate moments are exact, so the only approximation is the conditional replacement in Eq.~\eqref{eq:manuel-sewing}. The two distributions share the same old-patch marginal and differ only in how they predict the added outcome,
\begin{equation}
p(z_1,x_2,y_3)=p_{12}(z_1,x_2)p(y_3\mid z_1,x_2),\qquad
\widetilde p(z_1,x_2,y_3)=p_{12}(z_1,x_2)p(y_3\mid x_2).
\label{cmi-app:factorization-comparison}
\end{equation}
Relative entropy quantifies the discrepancy between these two distributions. Writing $\mathbf x=(z_1,x_2,y_3)$ for a complete outcome configuration, it is
\begin{equation}
D(p\Vert\widetilde p)=\sum_{\mathbf x}p(\mathbf x)\log\frac{p(\mathbf x)}{\widetilde p(\mathbf x)}, 
\label{cmi-app:relative-entropy-definition}
\end{equation}
where terms with $p(\mathbf x)=0$ contribute zero. Substituting Eq.~\eqref{cmi-app:factorization-comparison} cancels the common factor $p_{12}(z_1,x_2)$ inside the logarithm and gives
\begin{equation}
D(p\Vert\widetilde p)=\sum_{z_1,x_2,y_3=\pm1}p(z_1,x_2,y_3)\log\frac{p(y_3\mid z_1,x_2)}{p(y_3\mid x_2)}
=I(\mathcal X^{(3)}:\mathcal X^{(1)}\mid\mathcal X^{(2)}).
\label{cmi-app:relative-entropy}
\end{equation}
Thus the information that qubit 1 adds beyond qubit 2 measures the discrepancy between the true distribution and the reconstruction used by closure.

The error in the missing moment is bounded by the distance between these distributions because the outcome product has magnitude one. Using the exact and reconstructed averages from Eqs.~\eqref{eq:manuel-exact-moment} and~\eqref{eq:manuel-prediction}, we obtain
\begin{equation}
|m_{Z_1X_2Y_3}-\tilde m_{Z_1X_2Y_3}|
=\left|\sum_{\mathbf x}z_1x_2y_3\,[p(\mathbf x)-\widetilde p(\mathbf x)]\right|
\le\|p-\widetilde p\|_1,
\label{cmi-app:example-distribution-error}
\end{equation}
where $\|p-\widetilde p\|_1=\sum_{\mathbf x}|p(\mathbf x)-\widetilde p(\mathbf x)|$. Pinsker's inequality relates this distance to relative entropy through $\|p-\widetilde p\|_1\le\sqrt{2D(p\Vert\widetilde p)}$. Combining this inequality with Eq.~\eqref{cmi-app:relative-entropy} gives
\begin{equation}
|m_{Z_1X_2Y_3}-\tilde m_{Z_1X_2Y_3}|
\le\sqrt{2I(\mathcal X^{(3)}:\mathcal X^{(1)}\mid\mathcal X^{(2)})}.
\label{cmi-app:example-fresh}
\end{equation}

The same argument applies to a general query $Q=sP_R\sigma_a$ from Sec.~\ref{cmi-app:general}. The added outcome on qubit 3 becomes $\mathcal X^{(a)}$, the conditioning outcome on qubit 2 becomes the collection $\mathcal X^{(C)}$, and the remaining old outcome on qubit 1 becomes the collection $\mathcal X^{(R\setminus C)}$. The old-patch distribution is now on $R\cup C$, and the requested outcome product is $s\left(\prod_{i\in R}\mathcal X^{(i)}\right)\mathcal X^{(a)}$. Its magnitude remains one, so the same factorization and Pinsker argument give
\begin{equation}
|m_Q-\tilde m_Q|
\le\sqrt{2I(\mathcal X^{(a)}:\mathcal X^{(R\setminus C)}\mid\mathcal X^{(C)})}.
\label{cmi-app:fresh}
\end{equation}

The gate angle $\theta_j$ determines how much of the prediction error enters the updated retained moment. With exact pre-gate moments, the cosine input in Eq.~\eqref{alg-app:gate-update} introduces no error, so the general query $Q=sP_R\sigma_a$ gives
\begin{equation}
|m'_P-\tilde m'_P|=|\sin\theta_j|\,|m_Q-\tilde m_Q|\le|\sin\theta_j|\sqrt{2I(\mathcal X^{(a)}:\mathcal X^{(R\setminus C)}\mid\mathcal X^{(C)})}.
\label{cmi-app:example-gate-error}
\end{equation}
During repeated propagation, the input moments can also carry errors from earlier predictions. The next subsection accounts for those inherited errors and follows their effect through the circuit.

\subsection{Sensitivity of one prediction to inaccurate input moments}

The sensitivity estimate uses the old-patch contributions $a_c$ and conditional means $b_c$ defined in Eqs.~\eqref{cmi-app:a-transform} and~\eqref{cmi-app:conditional-mean}. To track errors in each conditional mean $b_c$, we name the probability of each conditioning group and its contribution to the mean added outcome. The probability $\pi_c$ of conditioning group $c$ is
\begin{equation}
\pi_c:=\Pr(\mathcal X^{(C)}=c)=2^{-|C|}\sum_{T\subseteq C}\chi_T(c)m_{P_T}.
\label{cmi-app:pi-transform}
\end{equation}
The prediction patch supplies the contribution $n_c$ of group $c$ to the mean added outcome,
\begin{equation}
n_c:=\mathbb E[\mathcal X^{(a)}1_{\{\mathcal X^{(C)}=c\}}]=2^{-|C|}\sum_{T\subseteq C}\chi_T(c)m_{\sigma_aP_T}.
\label{cmi-app:n-transform}
\end{equation}
Thus the group contribution satisfies $n_c=\pi_cb_c$, including zero-probability groups under the stated conventions. For exact physical moments, the contributions $a_c$ and $n_c$ satisfy $|a_c|,|n_c|\le\pi_c$ because the outcomes and their products have magnitude one. Substituting the approximate moments $\tilde{\mathbf m}$ into the linear expressions for $a_c$, $\pi_c$, and $n_c$ defines the estimated old-patch contributions $\tilde a_c$, group probabilities $\tilde\pi_c$, and contributions $\tilde n_c$ to the mean added outcome. The bounded rule in Eq.~\eqref{cmi-app:bounded} clips the ratio $\tilde n_c/\tilde\pi_c$ when the estimated group probability satisfies $\tilde\pi_c>0$ and sets the bounded conditional mean to $\tilde b_c=0$ otherwise.

The approximate moments $\tilde{\mathbf m}$ may be arbitrary real numbers. Here we write $\tilde m_Q(\mathbf m)$ and $\tilde m_Q(\tilde{\mathbf m})$ to distinguish the missing-moment predictions evaluated from the exact input moments $\mathbf m$ and approximate input moments $\tilde{\mathbf m}$, with the same query and conditioning choices. The following lemma bounds the difference of the estimated moment with exact moment inputs $\tilde m_Q(\mathbf m)$ compared with inexact ones $\tilde m_Q(\tilde{\mathbf m})$.

\begin{lemma}[Sensitivity of a conditional prediction]
\label{cmi-app:scalar-lemma}
For a fixed missing-moment query $Q$, let $\mathbf m$ contain exact physical moments and let $\tilde{\mathbf m}$ contain arbitrary approximate moments. The missing-moment predictions $\tilde m_Q(\mathbf m)$ and $\tilde m_Q(\tilde{\mathbf m})$ from the bounded closure rule satisfy
\begin{equation}
|\tilde m_Q(\tilde{\mathbf m})-\tilde m_Q(\mathbf m)|\le\sum_c\left(|\tilde a_c-a_c|+|\tilde n_c-n_c|+|\tilde\pi_c-\pi_c|\right).
\label{cmi-app:moment-stability}
\end{equation}
\end{lemma}

\begin{proof}
We first bound the error in each conditional mean $\tilde b_c$, weighted by the exact group probability $\pi_c$. Specifically, we show that
\begin{equation}
\pi_c|\tilde b_c-b_c|\le|\tilde n_c-n_c|+|\tilde\pi_c-\pi_c|.
\label{cmi-app:scalar-bound}
\end{equation}
The group probability $\pi_c$, conditional mean $b_c$, and contribution $n_c$ to the mean added outcome satisfy $\pi_cb_c=n_c$. Thus the left side of Eq.~\eqref{cmi-app:scalar-bound} is the weighted error $|\pi_c\tilde b_c-n_c|$. If the estimated group probability satisfies $\tilde\pi_c>0$ and the ratio $\tilde n_c/\tilde\pi_c$ is not clipped, then
\begin{equation}
|\pi_c\tilde b_c-n_c|=|(\pi_c-\tilde\pi_c)\tilde b_c+\tilde n_c-n_c|\le|\pi_c-\tilde\pi_c|+|\tilde n_c-n_c|.
\label{cmi-app:unclipped-stability}
\end{equation}
If the ratio $\tilde n_c/\tilde\pi_c$ is clipped at $1$, then $\tilde b_c=1$ and $\tilde n_c\ge\tilde\pi_c$. Since $n_c\le\pi_c$, we obtain
\begin{equation}
|\pi_c\tilde b_c-n_c|=\pi_c-n_c=(\pi_c-\tilde\pi_c)+(\tilde\pi_c-\tilde n_c)+(\tilde n_c-n_c)\le|\pi_c-\tilde\pi_c|+|\tilde n_c-n_c|.
\label{cmi-app:clipped-stability}
\end{equation}
Clipping the ratio $\tilde n_c/\tilde\pi_c$ at $-1$ gives the same bound after reversing the signs of the contributions $n_c$ and $\tilde n_c$ to the mean added outcome. If the estimated group probability satisfies $\tilde\pi_c\le0$, the bounded rule assigns $\tilde b_c=0$, and $|\pi_c\tilde b_c-n_c|=|n_c|\le\pi_c\le|\pi_c-\tilde\pi_c|$. This proves Eq.~\eqref{cmi-app:scalar-bound} in every case.

The complete prediction bound follows by combining the contributions from all conditioning groups. The grouped prediction $\tilde m_Q=s\sum_c a_cb_c$ from Eq.~\eqref{cmi-app:group-prediction} also holds for the implemented rule with the estimated quantities. The difference between the estimated group contribution $\tilde a_c\tilde b_c$ and exact-input group contribution $a_cb_c$ separates as
\begin{equation}
\tilde a_c\tilde b_c-a_cb_c=(\tilde a_c-a_c)\tilde b_c+a_c(\tilde b_c-b_c).
\label{cmi-app:prediction-difference}
\end{equation}
Taking absolute values and summing over $c$, using $|s|=1$, $|\tilde b_c|\le1$, and $|a_c|\le\pi_c$, and applying Eq.~\eqref{cmi-app:scalar-bound} proves Eq.~\eqref{cmi-app:moment-stability}.
\end{proof}

Lemma~\ref{cmi-app:scalar-lemma} ensures that the sensitivity bound for the predicted moment $\tilde m_Q$ does not diverge as a group probability $\pi_c$ approaches zero. Bounding the change in the conditional mean $b_c$ alone could introduce a large factor $1/\pi_c$. However, the contribution $a_cb_c$ to the predicted moment includes the old-patch factor $a_c$, whose magnitude satisfies $|a_c|\le\pi_c$. This weighting compensates for the sensitivity of the conditional mean on rare events.

\subsection{Accumulation of moment errors in real time}
\label{cmi-app:uniform-depth-bound}

The maximum patch size limits how many disjoint gates can amplify a moment error within one circuit layer. For first-order Trotter evolution, the rotation angles determine how much these errors can accumulate over a physical time $T$. We compare the propagated estimates $\tilde m_P$ with the exact moments $m_P$ of the same Trotter circuit, so the bound measures the error introduced by closure. After the final layer of a depth-$D$ circuit, the largest absolute error in a retained moment is
\begin{equation}
E_D:=\max_{P\in\mathcal S}|\tilde m_P-m_P|.
\label{cmi-app:final-moment-error}
\end{equation}

\begin{theorem}[Moment error in first-order real-time Trotter evolution]
\label{cmi-app:depth-theorem}
Consider a first-order Trotter simulation to time $T$ of a Hamiltonian $H=\sum_{\alpha=1}^{M}J_\alpha P_\alpha$ with Pauli terms of weight at most two and arbitrary connectivity. In each Trotter step, the terms are arranged in fixed layers $L_1,\ldots,L_d$, with disjoint supports within each layer. Suppose the simulation retains all moments on fixed patches of at most $v$ sites. For each missing query $Q=sP_R\sigma_a$, assume a fixed admissible conditioner $C\subseteq R$ with $|C|\le k$ and measured CMI at most $\varepsilon$ in the exact pre-gate state. Let $K=3\cdot 2^{k/2}$. Under the bounded closure rule of Eq.~\eqref{cmi-app:bounded}, the largest retained-moment error satisfies
\begin{equation}
E_D\le\frac{\sqrt{2\varepsilon}}{K}\left[\exp\!\left(2KvT\sum_{h=1}^{d}\max_{\alpha\in L_h}|J_\alpha|\right)-1\right]\le\frac{\sqrt{2\varepsilon}}{K}\left[\exp\!\left(2KvT\sum_{\alpha=1}^{M}|J_\alpha|\right)-1\right].
\label{cmi-app:uniform-depth}
\end{equation}
\end{theorem}

This theorem qualitatively shows that spatial Markovianity, as estimated by the measured CMI, determines the errors of Patchwork Propagation. It gives a useful quantitative guarantee when spatial Markovianity makes the measured CMI very small with only a few conditioning qubits. In Fig.~\ref{fig:regime-cuts}, for example, with $k=3$ the mean closure CMI stays below $5\times10^{-3}$ nats at every sampled cycle across all four trajectories and falls to $\sim4\times10^{-5}$ nats by cycle 30 in the thermalizing regime. These averages, while not worst-case bounds, illustrate favorable spatial Markovianity. The sensitivity constant $K=3\cdot 2^{k/2}$ then controls how errors already present in the stored moments affect subsequent predictions. Its factor $2^{k/2}$ arises from combining errors across up to $2^k$ input moments in each contribution to the sensitivity estimate.

However, the bound grows exponentially with evolution time $T$ and gives no general convergence rate as the patch size or conditioning budget increases. Increasing the conditioning budget $k$ involves a trade-off between a larger sensitivity bound $K$ and a potentially smaller measured CMI. The reduction in CMI generally improves accuracy in our numerics, but the bound can obscure this benefit. Similarly, at fixed $\varepsilon$ and $k$, the bound grows with the maximum patch size $v$ because the proof allows up to $v$ amplifying updates per layer. Larger patches make previously missing moments directly available and change the remaining closure queries, while the maximum error $E_D$ covers a larger set of retained moments. The dependence on $v$ therefore combines several effects and does not capture the improvement in local predictions that we generally observe numerically. Our numerical results thus suggest that these unfavorable dependences largely reflect the looseness of the worst-case bound rather than the behavior of the method in the regimes studied.

The additional moments retained by larger patches nevertheless provide an exact limit at fixed circuit depth. Once a retained patch contains the backward light cone of a requested local Pauli $P$, every string generated by propagating $P$ backward remains in $\mathcal S$. Both conditional closure and support truncation then give $\tilde m_P=m_P$, since every input relevant to this prediction is retained. Enlarging the patches can therefore eliminate the approximation entirely, even though the theorem does not describe how the error approaches this limit. For smaller patches, we assess accuracy in practice through the convergence of the computed observables as the patch size and conditioning budget increase, as shown in Figs.~\ref{fig:patch28ladders} and~\ref{fig:patch28depth}.

\begin{proof}
We first bound the sensitivity of one missing-moment prediction, then follow the resulting errors through a gate, a layer, and the complete circuit. The moments $m_{P_T}$ and $m_{\sigma_aP_T}$ enter the denominator and numerator, respectively, of the conditional mean $b_c$ in Eq.~\eqref{cmi-app:conditional-mean}. The moments $m_{P_RP_T}$ determine the old-patch contributions $a_c$ in Eq.~\eqref{cmi-app:a-transform} that enter the grouped gate update of Eq.~\eqref{eq:closed-moment-update}. For an update of $m_P$ that requires a missing partner, the largest absolute error among the retained inputs is
\begin{equation}
E:=\max_{T\subseteq C}\max\bigl\{|\tilde m_P-m_P|,\;|\tilde m_{P_T}-m_{P_T}|,\;|\tilde m_{\sigma_aP_T}-m_{\sigma_aP_T}|,\;|\tilde m_{P_RP_T}-m_{P_RP_T}|\bigr\}.
\label{cmi-app:input-error}
\end{equation}

To bound the combined error in the old-patch contributions $a_c$, we apply the Cauchy--Schwarz inequality to their absolute errors and a sequence of ones. There are $2^{|C|}$ conditioning configurations, so
\[
\sum_c|\tilde a_c-a_c|\le\left(\sum_c1^2\right)^{1/2}\left(\sum_c|\tilde a_c-a_c|^2\right)^{1/2}=2^{|C|/2}\left(\sum_c|\tilde a_c-a_c|^2\right)^{1/2}.
\]
The old-patch contributions $a_c$ are a normalized binary Fourier transform of the moments $m_{P_RP_T}$. Orthogonality of this transform relates the sum of squared contribution errors to the sum of squared moment errors,
\[
\sum_c|\tilde a_c-a_c|^2=2^{-|C|}\sum_{T\subseteq C}|\tilde m_{P_RP_T}-m_{P_RP_T}|^2.
\]
Substituting this identity gives
\begin{equation}
\sum_{c\in\{-1,1\}^{C}}|\tilde a_c-a_c|\le\left(\sum_{T\subseteq C}|\tilde m_{P_RP_T}-m_{P_RP_T}|^2\right)^{1/2}\le 2^{k/2}E.
\label{cmi-app:uniform-transform-bound}
\end{equation}
The second inequality follows because there are at most $2^k$ subsets $T\subseteq C$ and each moment error is at most $E$. The same estimate bounds the sums of errors $\sum_c|\tilde n_c-n_c|$ in the contributions to the mean added outcome and $\sum_c|\tilde\pi_c-\pi_c|$ in the group probabilities. Substituting these three estimates into Eq.~\eqref{cmi-app:moment-stability} gives
\begin{equation}
|\tilde m_Q(\tilde{\mathbf m})-\tilde m_Q(\mathbf m)|\le 3\cdot 2^{k/2}E=KE.
\label{cmi-app:uniform-stability}
\end{equation}
Thus the conditioning budget $k$ enters through the sensitivity constant $K$ of a single prediction.

Each active gate update combines the inherited prediction-error bound $KE$ with the fresh closure-error bound $\sqrt{2\varepsilon}$ from Eq.~\eqref{cmi-app:fresh}. Group the gates into layers of disjoint supports, and let $s_\ell=\max_{j\in\ell}|\sin\theta_j|$ be the largest sine factor in circuit layer $\ell$. Subtracting the exact moment update from the approximate update gives
\begin{equation}
|\tilde m'_P-m'_P|\le|\cos\theta|E+|\sin\theta|\bigl(KE+\sqrt{2\varepsilon}\bigr)\le(1+Ks_\ell)E+s_\ell\sqrt{2\varepsilon}.
\label{cmi-app:uniform-one-gate}
\end{equation}
The same estimate holds when the sine partner is already stored, since its error is at most the largest retained-input error $E$ and $K\ge1$. Commuting moments carry their existing errors forward.

To pass from one gate to an entire layer, we count how many updates can successively amplify an error. Starting from a retained moment at the end of the layer, we trace its dependence backward by following one retained input at each update. This defines a \emph{dependency path}. An update is active when the current Pauli string anticommutes with the gate generator. Since Eq.~\eqref{cmi-app:uniform-one-gate} uses the largest input error $E$, it suffices to count the active updates along each path.

Disjoint gates limit each dependency path to at most $v$ active updates per layer. The final moment is supported on at most $v$ sites. Since $C\subseteq R$, any new site encountered along the backward path must belong to a gate already crossed. No remaining gate in the layer can act on that site. Each active gate must therefore touch a different site of the starting support, giving at most $v$ active updates. For full-buffer conditioning on a nearest-neighbor chain with all length-$v$ intervals retained, the same argument uses the smallest enclosing interval, including identity sites. Conditioning stays within the old interval, and a gate can extend it only by one adjacent site, so the same count applies.

The one-gate estimate now gives a recurrence for the largest retained-moment error $E_\ell$ after layer $\ell$. The incoming error is amplified at most $v$ times, while the fresh errors contribute a geometric series,
\begin{equation}
E_\ell\le(1+Ks_\ell)^v E_{\ell-1}+s_\ell\sqrt{2\varepsilon}\sum_{r=0}^{v-1}(1+Ks_\ell)^r.
\label{cmi-app:uniform-one-layer}
\end{equation}
Here $r$ counts the later active updates that can amplify each fresh error. Summing the series and adding $\sqrt{2\varepsilon}/K$ to both sides gives
\[
E_\ell+\frac{\sqrt{2\varepsilon}}{K}\le(1+Ks_\ell)^v\left(E_{\ell-1}+\frac{\sqrt{2\varepsilon}}{K}\right).
\]
Iterating from $E_0=0$ over the $D$ circuit layers gives
\[
E_D\le\frac{\sqrt{2\varepsilon}}{K}\left[\prod_{\ell=1}^{D}(1+Ks_\ell)^v-1\right].
\]

It remains to express the layer product in terms of the evolution time $T$. In a first-order Trotter step of duration $\Delta t$, each term $J_\alpha P_\alpha$ generates one rotation $e^{-i\Delta t J_\alpha P_\alpha}$ with angle $\theta_\alpha=2J_\alpha\Delta t$. The layers $L_1,\ldots,L_d$ are those specified in the theorem. Since $|\sin\theta_\alpha|\le|\theta_\alpha|$ and each layer occurs $T/\Delta t$ times, the sine factors satisfy
\[
\sum_{\ell=1}^{D}s_\ell\le 2T\sum_{h=1}^{d}\max_{\alpha\in L_h}|J_\alpha|\le 2T\sum_{\alpha=1}^{M}|J_\alpha|.
\]
The first bound counts only the strongest coupling in each layer. The second uses the fact that each Hamiltonian term occurs once per step. Substituting into $\prod_{\ell=1}^{D}(1+Ks_\ell)^v\le\exp(Kv\sum_{\ell=1}^{D}s_\ell)$ proves Eq.~\eqref{cmi-app:uniform-depth}. The final loosening gives a simpler expression, but replaces the sum of layer maxima by the generally extensive total coupling strength $\sum_{\alpha=1}^{M}|J_\alpha|$. It can therefore introduce an exponential dependence on system size even when the layer sum remains bounded.

The same sensitivity argument could be extended to imaginary-time updates by also tracking the normalization in Eq.~\eqref{eq:imaginary-update} via an approach analogous to those used in Ref.~\cite{rudolph2026thermal}.
\end{proof}

\section{Measured conditional independence of high-temperature Gibbs states}
\label{thermal-cmi:appendix}

We prove that the measured CMI used by conditional closure is small for sufficiently high-temperature Gibbs states of local Hamiltonians. Our bound holds for the measured CMI relevant to Markov covers and for arbitrary system geometries, including lattices with loops, provided that the interaction strength and the number of Hamiltonian terms acting on each site are bounded.

\subsection{Statement}

Consider an $n$-qubit Hamiltonian $H=\sum_{\alpha=1}^{M}J_\alpha P_\alpha$, where each $P_\alpha$ is a nonidentity Hermitian Pauli string and the real coefficients satisfy $|J_\alpha|\le J$ with $J>0$. At inverse temperature $\beta\ge0$, the Gibbs state is $\rho_\beta=e^{-\beta H}/\operatorname{Tr}(e^{-\beta H})$. 

The temperature required by the bound depends on how many Hamiltonian terms overlap. The support $\operatorname{supp}(P_\alpha)$ consists of the qubits on which $P_\alpha$ acts nontrivially. Define the overlap degree $\Delta$ as the largest number of terms sharing a qubit with any one term,
\begin{equation}
\Delta=\max_\alpha\bigl|\{\alpha':
\operatorname{supp}(P_{\alpha'})\cap
\operatorname{supp}(P_\alpha)\ne\varnothing\}\bigr|.
\label{thermal-cmi:degree}
\end{equation}
This count includes the term itself. If each term acts on a bounded number of qubits and each qubit belongs to a bounded number of terms, then $\Delta$ remains bounded as the system grows. Apart from this, the topology is arbitrary and, in particular, the interactions may form loops.

We next define a distance measure that counts how many interactions are needed to connect two regions. For disjoint nonempty regions $T,S$, define $d_H(T,S)$ as the smallest number of distinct Hamiltonian terms in a sequence whose first term acts on a qubit in $T$, whose last term acts on a qubit in $S$, and whose consecutive terms share a qubit. Set $d_H(T,S)=\infty$ if no such sequence exists. For nearest-neighbor interactions, this is the shortest number of bonds connecting the regions. For finite-range interactions, it is at least the spatial separation divided by the interaction range.

We use the measurement-outcome notation introduced previously. Namely, for a fixed choice of local Pauli axes, $\mathcal X^{(i)}\in\{-1,1\}$ is the outcome on qubit $i$, and $\mathcal X^{(\Lambda)}$ collects the outcomes in a region $\Lambda$. The quantity $I_{\rho_\beta}(\mathcal X^{(T)}:\mathcal X^{(S)}\mid\mathcal X^{(C)})$ measures how much the outcomes in $S$ add to predictions about $T$ once the outcomes in $C$ are known. The subscript specifies that the probabilities come from the Gibbs state $\rho_\beta$ and, as previously, we use natural logarithms.

\begin{theorem}[Measured CMI and closure error of a Gibbs state]
\label{thermal-cmi:theorem}
Define the inverse-temperature threshold
\begin{equation}
\beta_* = J^{-1}\log\!\left(1+\frac{1}{e(e+1)\Delta}\right).
\label{thermal-cmi:threshold}
\end{equation}
Suppose $0\le\beta<\beta_*$, and write $r_\beta=\beta/\beta_*$ for the dimensionless inverse-temperature ratio. Let $a$ be a target qubit, $S$ a nonempty region, and $C$ a conditioning region, with $\{a\},S,C$ pairwise disjoint. Write $d_H=d_H(\{a\},S)$ for the interaction distance from the target to $S$. For every choice of local Pauli measurement axes,
\begin{equation}
I_{\rho_\beta}\bigl(\mathcal X^{(a)}:\mathcal X^{(S)}
\mid\mathcal X^{(C)}\bigr)
\le 8r_\beta^{2d_H}.
\label{thermal-cmi:bound}
\end{equation}
For conditional closure in these measurement axes, consider a missing Pauli string $Q=sP_R\sigma_a$, where $P_R$ is the retained factor with nonidentity support $R$, $\sigma_a$ acts on the added qubit $a$, and $s=\pm1$. Take $S=R\setminus C$. If the conditional prediction $\tilde m_Q$ uses exact Gibbs-state moments, then
\begin{equation}
|m_Q-\tilde m_Q|
\le\sqrt{2I_{\rho_\beta}\bigl(\mathcal X^{(a)}:
\mathcal X^{(S)}\mid\mathcal X^{(C)}\bigr)}
\le4r_\beta^{d_H}.
\label{thermal-cmi:closure}
\end{equation}
\end{theorem}

In this manner, the theorem shows that sufficiently high-temperature thermal states are approximately spatially Markovian. That is, their measured CMI decays exponentially with the interaction distance between the target and the unconditioned region, for every choice of local Pauli measurement axes.

This in turn establishes the existence of a Markov cover representation from which long-range Pauli expectations can be predicted using local reduced density matrices. Repeatedly applying the sewing rule of Eq.~\eqref{eq:sewing-general} with conditioning radius $r$ gives a reconstructed outcome distribution $q$ satisfying $D(p\Vert q)\le8n r_\beta^{2r}$, where $p$ is the true distribution in the requested measurement axes. Pinsker's inequality therefore bounds the Pauli-expectation error by $4\sqrt n\,r_\beta^r$. Thus, accuracy $\delta$ requires only $r=O(\log(n/\delta))$ at fixed $r_\beta<1$. The size of this representation depends on how many qubits lie within that radius. On a finite-range lattice of dimension $d_{\mathrm{sp}}$, storing the required local moments costs $n\exp[O(\log^{d_{\mathrm{sp}}}(n/\delta))]$, which is polynomial in one dimension and quasipolynomial in higher fixed dimensions.

However, the theorem establishes the accuracy of this representation only once its local moments are available. Whether those moments can be computed efficiently from the Hamiltonian requires a further guarantee. The results in Fig.~\ref{fig:kagome} give numerical evidence that Patchwork Propagation can construct the representation accurately in practice. Establishing whether its complete preparation procedure admits an end-to-end error guarantee remains an open question for future work.

\subsection{Proof}

At $\beta=0$, the measurement outcomes are independent and closure is exact. Suppose therefore that $0<\beta<\beta_*$. To quantify the information omitted by closure, we compare the target prediction $p(x^{(a)}\mid x^{(S)},x^{(C)})$, which uses the distant outcomes, with $p(x^{(a)}\mid x^{(C)})$, which uses only the conditioning region.
For combined outcomes $x=(x^{(a)},x^{(S)},x^{(C)})$, define the logarithmic ratio
\begin{equation}
L(x):=\log\frac{p(x^{(a)}\mid x^{(S)},x^{(C)})}{p(x^{(a)}\mid x^{(C)})}=\log\frac{p(x^{(a)},x^{(S)},x^{(C)})\,p(x^{(C)})}{p(x^{(a)},x^{(C)})\,p(x^{(S)},x^{(C)})}.
\label{thermal-cmi:ratio}
\end{equation}
The measured CMI is precisely the average of this log ratio over the actual joint measurement outcomes,
\begin{equation}
I_{\rho_\beta}(\mathcal X^{(a)}:\mathcal X^{(S)}\mid\mathcal X^{(C)})=\mathbb E[L].
\label{thermal-cmi:mean-log-ratio}
\end{equation}
Here $\mathbb E$ denotes the average weighted by the true joint probabilities $p(x^{(a)},x^{(S)},x^{(C)})$.
We will first bound $|L(x)|$ for every outcome, then use normalization of the conditional probabilities to bound this average.

The expression for $L(x)$ in Eq.~\eqref{thermal-cmi:ratio} reduces the problem to understanding four logarithmic marginal probabilities. We expand these logarithms about $\beta=0$ using a cluster expansion, which organizes the corrections according to the Hamiltonian interactions involved. This organization will let us identify which contributions cancel in the conditional-probability ratio and bound those that remain. \\

To apply established cluster-expansion results, we first express each marginal probability through an expectation of the Gibbs operator. 
Let $\Pi_{\Lambda,x}$ project onto the specified Pauli eigenstate at each measured site in $\Lambda$ and act as the identity on every unmeasured site. The Born rule gives the marginal probability
\begin{equation}
p(x^{(\Lambda)})
=\operatorname{Tr}(\rho_\beta\Pi_{\Lambda,x})
=\frac{\operatorname{Tr}(\Pi_{\Lambda,x}e^{-\beta H})}
{\operatorname{Tr}(e^{-\beta H})}.
\label{thermal-cmi:born-rule}
\end{equation}
To write this probability using product density operators, we replace each identity factor on an unmeasured site by $I/2$. 
That is, we write $|x^{(i)}\rangle$ for the eigenstate corresponding to the chosen Pauli outcome on site $i$, let $\Lambda^c$ denote the unmeasured sites and define the product density operator
\begin{equation}
\omega_{\Lambda,x}
:=
\left(\bigotimes_{i\in\Lambda}
|x^{(i)}\rangle\langle x^{(i)}|\right)
\otimes\frac{I_{\Lambda^c}}{2^{n-|\Lambda|}}
=
2^{-(n-|\Lambda|)}\Pi_{\Lambda,x}, 
\label{thermal-cmi:product-density}
\end{equation}
where the final equality uses the identities already included in $\Pi_{\Lambda,x}$.
For any product density operator $\omega=\bigotimes_i\omega_i$, we now define $Z_\omega(\beta)=\operatorname{Tr}(\omega e^{-\beta H})$. Equation~\eqref{thermal-cmi:product-density} gives $\operatorname{Tr}(\Pi_{\Lambda,x}e^{-\beta H})=2^{n-|\Lambda|}Z_{\omega_{\Lambda,x}}(\beta)$. Similarly, $\operatorname{Tr}(e^{-\beta H})=2^nZ_{I/2^n}(\beta)$. Substituting these expressions into the Born probability gives
\begin{equation}
p(x^{(\Lambda)})
=\frac{2^{n-|\Lambda|}Z_{\omega_{\Lambda,x}}(\beta)}
{2^nZ_{I/2^n}(\beta)}
=2^{-|\Lambda|}\frac{Z_{\omega_{\Lambda,x}}(\beta)}
{Z_{I/2^n}(\beta)}.
\label{thermal-cmi:probability}
\end{equation}
We now take the logarithm of the marginal probability $p(x^{(\Lambda)})$. Applying this to Eq.~\eqref{thermal-cmi:probability} gives
\begin{equation}
\log p(x^{(\Lambda)})
=-|\Lambda|\log 2
+\log Z_{\omega_{\Lambda,x}}(\beta)
-\log Z_{I/2^n}(\beta).
\label{thermal-cmi:log-probability}
\end{equation}
The first term is an explicit normalization term. The other two terms both have the form $\log Z_\omega(\beta)$, evaluated for different product density operators $\omega$. We can therefore study every logarithmic marginal probability using one expansion for $\log Z_\omega(\beta)$. The choice of measured sites and outcomes enters through $\omega_{\Lambda,x}$. Adding a measured site $i$ replaces its factor $I/2$ by the projector onto the specified Pauli eigenstate, leaving all other factors unchanged. \\

At high temperature, a standard way to expand these logarithms is a cluster expansion. This organizes the corrections according to which local interactions connect the qubits involved. 
To see why connected interactions appear, recall that $Z_\omega(\beta)=\operatorname{Tr}(\omega e^{-\beta H})$ is the expectation of the Gibbs operator in a product density operator $\omega=\bigotimes_i\omega_i$. Write $\langle O\rangle_\omega=\operatorname{Tr}(\omega O)$ for an expectation in this product state. Expanding the logarithm about infinite temperature, $\beta=0$, gives
\begin{equation}
\log Z_\omega(\beta)
=-\beta\langle H\rangle_\omega
+\frac{\beta^2}{2}
\left(\langle H^2\rangle_\omega-\langle H\rangle_\omega^2\right)
+O(\beta^3).
\label{thermal-cmi:expansion-example}
\end{equation}
The first term contains individual Hamiltonian interactions. The second contains pairs of interactions, with the product of their separate expectations subtracted.
This subtraction removes contributions from pairs of interactions acting on disjoint sets of qubits. Their expectations factorize because $\omega$ is a product density operator. However, interactions that share a qubit need not factorize, so their joint contribution can remain. For example, terms acting on $\{1,2\}$ and $\{2,3\}$ are linked through qubit $2$. At higher orders, connected groups can extend further through successive overlaps. A cluster expansion organizes these connected contributions to all orders.

We use the expansion of Mann and Minko \cite[Lemma~27]{mann2024algorithmic} to organize these contributions. Returning to the example above, consider a cluster $\Gamma$ containing one appearance of an interaction on $\{1,2\}$ and one on $\{2,3\}$. Its qubit support is $\operatorname{supp}(\Gamma)=\{1,2,3\}$, while its size is $N(\Gamma)=2$ because it contains two interaction labels. The cluster weight $W_\omega(\Gamma;\beta)$ is the contribution that this cluster makes to $\log Z_\omega(\beta)$. The subscript $\omega$ identifies the product density operator used to evaluate it. In this example, the weight depends only on the factors $\omega_1,\omega_2,\omega_3$. For a measurement probability, these are the factors of $\omega_{\Lambda,x}$ defined in Eq.~\eqref{thermal-cmi:product-density}, so the weight can depend on the specified outcomes on these three qubits. More generally, $\operatorname{supp}(\Gamma)$ records all qubits touched by a cluster, while $N(\Gamma)$ counts its interaction labels, including repeated appearances of the same label.

The following lemma makes this organization useful for bounding local predictions. It states that each contribution depends only on the product-state factors within its support, and that the combined contribution of large clusters near a specified region is small. 

\begin{lemma}[Locality and decay of connected contributions, adapted from Ref.~\cite{mann2024algorithmic}]
\label{thermal-cmi:cluster}
For $0<\beta<\beta_*$ and any product density operator $\omega=\bigotimes_i\omega_i$, the logarithm of the Gibbs-operator expectation has the absolutely convergent expansion
\begin{equation}
\log Z_\omega(\beta)=\sum_\Gamma W_\omega(\Gamma;\beta).
\label{thermal-cmi:cluster-expansion}
\end{equation}
Changing any single-site factor $\omega_i$ outside the cluster support $\operatorname{supp}(\Gamma)$ leaves the cluster weight $W_\omega(\Gamma;\beta)$ unchanged.
For any qubit region $\Lambda$ and integer size cutoff $r\ge1$, the total absolute weight of all clusters that touch $\Lambda$ and contain at least $r$ interaction labels satisfies
\begin{equation}
\sum_{\substack{\operatorname{supp}(\Gamma)\cap\Lambda\ne\varnothing\\ N(\Gamma)\ge r}}
|W_\omega(\Gamma;\beta)|
\le |\Lambda|\,r_\beta^r,
\label{thermal-cmi:tail}
\end{equation}
where $r_\beta=\beta/\beta_*$ is the dimensionless ratio introduced in Theorem~\ref{thermal-cmi:theorem}.
\end{lemma}

Equation~\eqref{thermal-cmi:tail} bounds the total contribution of all clusters above the size cutoff $r$, including the growing number of ways to connect interactions. Since $r_\beta=\beta/\beta_*<1$, this total decreases exponentially with $r$. For clusters touching the target qubit, we take $\Lambda=\{a\}$, so the prefactor is one.
We now use this lemma to prove the measured-CMI bound, leaving its proof until later. 

\begin{proof}[Proof of Theorem~\ref{thermal-cmi:theorem}]

To identify which clusters contribute to $L(x)$, we first write its four marginal probabilities in terms of Gibbs-operator expectations using Eq.~\eqref{thermal-cmi:probability}. The factors $2^{-|\Lambda|}$ cancel because the numerator and denominator contain the same total number of measured sites. The common Gibbs normalization also cancels, leaving
\begin{equation}
L(x)
=\log Z_{\omega_{\{a\}\cup S\cup C,x}}(\beta) +\log Z_{\omega_{C,x}}(\beta) -\log Z_{\omega_{\{a\}\cup C,x}}(\beta) -\log Z_{\omega_{S\cup C,x}}(\beta).
\label{thermal-cmi:four-expansions}
\end{equation}
The four product density operators use the same measurement axes and specified outcomes wherever their measured regions overlap. They differ only in which sites carry outcome projectors and which carry $I/2$.
We now substitute the cluster expansion into each of the four logarithms in Eq.~\eqref{thermal-cmi:four-expansions},
\begin{align}
L(x)
&=\sum_\Gamma\bigl[W_{\omega_{\{a\}\cup S\cup C,x}}(\Gamma;\beta)
+\ W_{\omega_{C,x}}(\Gamma;\beta) - W_{\omega_{\{a\}\cup C,x}}(\Gamma;\beta) -W_{\omega_{S\cup C,x}}(\Gamma;\beta)\bigr].
\label{thermal-cmi:expanded-ratio}
\end{align}
Since the expansions converge absolutely, we can collect the four weights belonging to each cluster as
\begin{align}
\ell_\Gamma(x)
:=W_{\omega_{\{a\}\cup S\cup C,x}}(\Gamma;\beta)
+W_{\omega_{C,x}}(\Gamma;\beta) 
-W_{\omega_{\{a\}\cup C,x}}(\Gamma;\beta)
-W_{\omega_{S\cup C,x}}(\Gamma;\beta),
\label{thermal-cmi:cluster-contribution}
\end{align}
so that $L(x)=\sum_\Gamma\ell_\Gamma(x)$. 

We can now examine which individual contributions $\ell_\Gamma(x)$ vanish.
First consider a cluster $\Gamma$ whose support does not contain the target $a$. Adding the outcome projector at $a$ changes none of the product-state factors within this support. By the locality statement in Lemma~\ref{thermal-cmi:cluster}, the cluster therefore has the same weight whether or not $a$ is measured. For every cluster satisfying this restriction, the four contributions cancel in pairs:
\begin{equation}
\ell_\Gamma(x)=\underbrace{W_{\omega_{\{a\}\cup S\cup C,x}}(\Gamma;\beta)-W_{\omega_{S\cup C,x}}(\Gamma;\beta)}_{=0}+\underbrace{W_{\omega_{C,x}}(\Gamma;\beta)-W_{\omega_{\{a\}\cup C,x}}(\Gamma;\beta)}_{=0}=0.
\label{thermal-cmi:cancel-target}
\end{equation}
Next consider a cluster $\Gamma$ whose support does not meet the distant region $S$. Inserting the outcome projectors on $S$ changes none of the product-state factors within this support so we have 
\begin{equation}
\ell_\Gamma(x)=\underbrace{W_{\omega_{\{a\}\cup S\cup C,x}}(\Gamma;\beta)-W_{\omega_{\{a\}\cup C,x}}(\Gamma;\beta)}_{=0}+\underbrace{W_{\omega_{C,x}}(\Gamma;\beta)-W_{\omega_{S\cup C,x}}(\Gamma;\beta)}_{=0}=0.
\label{thermal-cmi:cancel-distant}
\end{equation}
Thus, a cluster can contribute only if its support contains the target $a$ and at least one qubit in $S$ and so the full expansion reduces to
\begin{equation}
L(x)=\sum_{\substack{a\in\operatorname{supp}(\Gamma)\\ \operatorname{supp}(\Gamma)\cap S\ne\varnothing}}\ell_\Gamma(x).
\label{thermal-cmi:surviving-clusters}
\end{equation}
Every cluster in this remaining sum connects $a$ to $S$. Its distinct interaction labels therefore form a connected set joining these regions. By the definition of their interaction distance $d_H$, at least $d_H$ distinct labels are needed. The cluster size $N(\Gamma)$ counts these labels together with any repetitions, so $N(\Gamma)\ge d_H$. 

For finite $d_H$, we apply Lemma~\ref{thermal-cmi:cluster} with $\Lambda=\{a\}$ and $r=d_H$ separately to each of the four expansions. For any one of their product density operators $\omega$,
\begin{equation}
\sum_{\substack{a\in\operatorname{supp}(\Gamma)\\ \operatorname{supp}(\Gamma)\cap S\ne\varnothing}}|W_\omega(\Gamma;\beta)|\le\sum_{\substack{a\in\operatorname{supp}(\Gamma)\\ N(\Gamma)\ge d_H}}|W_\omega(\Gamma;\beta)|\le r_\beta^{d_H}.
\label{thermal-cmi:surviving-tail}
\end{equation}
The triangle inequality adds the contributions from the four expansions, giving
\begin{equation}
|L(x)|\le 4r_\beta^{d_H}.
\label{thermal-cmi:log-bound}
\end{equation}
Since the measured CMI is the average of $L(x)$, we immediately obtain
\begin{equation}
I_{\rho_\beta}(\mathcal X^{(a)}:\mathcal X^{(S)}\mid\mathcal X^{(C)})=\mathbb E[L]\le\mathbb E[|L|]\le4r_\beta^{d_H}.
\label{thermal-cmi:direct-cmi-bound}
\end{equation}
This already proves exponential decay with interaction distance.

We can obtain faster decay by also using normalization of the conditional probabilities. This constrains how the positive and negative values of $L(x)$ contribute to its average. We will use this constraint to replace the bound proportional to $r_\beta^{d_H}$ by one proportional to $r_\beta^{2d_H}$.
To see how normalization enters, fix the outcomes $x^{(S)}$ and $x^{(C)}$ and average $e^{-L(x)}$ over the target outcome. Substituting the conditional-probability ratio from Eq.~\eqref{thermal-cmi:ratio} gives
\begin{equation}
\sum_{x^{(a)}}p(x^{(a)}\mid x^{(S)},x^{(C)})e^{-L(x)}=\sum_{x^{(a)}}p(x^{(a)}\mid x^{(C)})=1,
\label{thermal-cmi:conditional-normalization}
\end{equation}
where the first equality cancels $p(x^{(a)}\mid x^{(S)},x^{(C)})$ against the denominator in $e^{-L(x)}$ and the remaining conditional probability sums to one. Since this holds for every choice of the fixed outcomes, averaging over $x^{(S)}$ and $x^{(C)}$ gives $\mathbb E[e^{-L}]=1$.
To bound the average of $L$, we now use Hoeffding's lemma~\cite{hoeffding1963probability}: for any real random variable $Y$ taking values in an interval of width $w$, the lemma gives
\begin{equation}
\log\mathbb E[e^Y]\le\mathbb E[Y]+\frac{w^2}{8}.
\label{thermal-cmi:hoeffding-lemma}
\end{equation}
We apply the lemma to $Y=-L$. Since $|L(x)|\le L_0$ for every outcome, $-L$ lies in an interval of width $2L_0$. Using the normalization identity $\mathbb E[e^{-L}]=1$, we obtain
\begin{equation}
0=\log\mathbb E[e^{-L}]\le-\mathbb E[L]+\frac{(2L_0)^2}{8}.
\label{thermal-cmi:hoeffding}
\end{equation}
Rearranging this inequality and taking $L_0=4r_\beta^{d_H}$ gives
\begin{equation}
I_{\rho_\beta}(\mathcal X^{(a)}:\mathcal X^{(S)}\mid\mathcal X^{(C)})=\mathbb E[L]\le\frac{L_0^2}{2}=8r_\beta^{2d_H},
\label{thermal-cmi:entropy}
\end{equation}
which proves Eq.~\eqref{thermal-cmi:bound}.

Finally, take $S=R\setminus C$ for the missing Pauli string $Q=sP_R\sigma_a$. The conditional-reconstruction bound in Eq.~\eqref{cmi-app:fresh} converts the measured CMI into an error in the predicted moment. Substituting Eq.~\eqref{thermal-cmi:bound} gives
\begin{equation}
|m_Q-\tilde m_Q|\le\sqrt{2I_{\rho_\beta}(\mathcal X^{(a)}:\mathcal X^{(S)}\mid\mathcal X^{(C)})}\le\sqrt{2\cdot8r_\beta^{2d_H}}=4r_\beta^{d_H}.
\end{equation}
Here $\tilde m_Q$ is the conditional prediction evaluated from exact Gibbs-state input moments.

\end{proof}

\begin{proof}[Proof of Lemma~\ref{thermal-cmi:cluster}]
We combine the expansion of Mann and Minko with their stated convergence theorem. Lemma~27 of Ref.~\cite{mann2024algorithmic} expresses $Z_\omega(\beta)$ using connected sets of Hamiltonian interactions. Their logarithmic expansion then gives the cluster weights $W_\omega(\Gamma;\beta)$ \cite[Sec.~II.C]{mann2024algorithmic}. In their normalized-trace convention, we take the single-site insertion to be $2\omega_i$. Each contribution depends only on the factors of $\omega$ at the sites touched by its interactions, which establishes the locality statement.

To control the sum of these contributions, set $u_*=e^{\beta_*J}-1=1/[e(e+1)\Delta]$. The estimates underlying Lemmas~23 and~28 of Ref.~\cite{mann2024algorithmic} bound each weight associated with a connected set of $j$ interactions in the expansion of $Z_\omega(\beta)$ by $(e^{\beta J}-1)^j$. Since $\beta=r_\beta\beta_*$, convexity gives
\begin{equation}
(e^{\beta J}-1)^j\le(r_\beta u_*)^j.
\label{thermal-cmi:activity}
\end{equation}
These are the weights before taking the logarithm. The weighted Koteck\'y--Preiss theorem converts their bound into a bound on the logarithmic cluster weights \cite[Theorem~2]{mann2024algorithmic}.

We apply that theorem with size weight $j$ and additional weight $j\log(1/r_\beta)$. Each interaction overlaps at most $\Delta$ labels, and at most $(e\Delta)^{j-1}$ connected sets of $j$ labels contain a specified label. The sum required by the convergence criterion, per interaction in a fixed connected set, is therefore bounded by
\begin{equation}
\Delta\sum_{j\ge1}(e\Delta)^{j-1}(eu_*)^j=\frac{\Delta e u_*}{1-e^2\Delta u_*}=1.
\label{thermal-cmi:convergence}
\end{equation}
Summing over the interactions in the fixed set verifies the theorem's hypothesis.

The theorem gives absolute convergence and bounds the total weighted cluster contribution $|W_\omega(\Gamma;\beta)|r_\beta^{-N(\Gamma)}$ from clusters meeting the support of any fixed Hamiltonian term by one. This also bounds the contribution from clusters touching any qubit in that support. Summing over the qubits in $\Lambda$ gives
\begin{equation}
\sum_{\operatorname{supp}(\Gamma)\cap\Lambda\ne\varnothing}|W_\omega(\Gamma;\beta)|r_\beta^{-N(\Gamma)}\le|\Lambda|.
\label{thermal-cmi:marked}
\end{equation}
Finally, restricting to clusters with $N(\Gamma)\ge r$ and using $r_\beta^{N(\Gamma)}\le r_\beta^r$ gives Eq.~\eqref{thermal-cmi:tail}.
\end{proof}

\section{Relation to prior work}
\label{app:spatial-markovianity-literature}

The structural feature exploited by our algorithm appears throughout the literature under related notions of local predictability, conditional dependence, and spatial Markovianity. These ideas connect compressed state descriptions to learning, tomography, and simulation. Here we summarize these connections and explain how conditional closure uses them to propagate local information.\\

\paragraph*{Resource theories.}

Conditional dependence already has operational resource interpretations. The resource theory in Ref.~\cite{wakakuwa2017operational} takes quantum Markov chains as free states, with quantum CMI monotone under a specified class of operations. In Ref.~\cite{berta2018deconstruction}, quantum CMI is identified with the minimum asymptotic noise rate for deconstructing correlations. This task makes one subsystem recoverable from the conditioning region while preserving the marginal on the other two subsystems. The spatial extent of conditional dependence also enters many-body physics through Markov length, which has been connected to mixed-state phase stability and local reversibility under appropriate assumptions~\cite{sang2025stability}. These operational interpretations establish conditional dependence as a resource beyond entanglement or magic.\\

\paragraph*{Recovery and learning.}

Quantum recovery theory connects small quantum CMI to approximate reconstruction by acting only on the conditioning region~\cite{fawzi2015quantum}. Related conditional-independence properties also support learning from local measurements. In Ref.~\cite{alhambra2026conditional}, bounds on a quantum conditional-information measure enable learning compact representations of translation-invariant thermal spin chains. Exponential quantum-CMI decay similarly permits reconstruction of one-dimensional states and channels from local tomography~\cite{liu2026efficiently}. These results turn local predictability into reconstruction procedures with polynomial sample complexity. The same idea has been applied to experimentally prepared mixed states. The protocol in Ref.~\cite{votto2026learning} learns a matrix product operator from local randomized measurements and estimates its fidelity with the experimental state. Its analysis uses finite correlation lengths and approximate factorization of purities and overlaps, related to R\'enyi-Markov lengths, together with additional tensor-network assumptions. The method is demonstrated on systems of up to 96 qubits, illustrating how local information can support reconstruction of a large mixed state.\\

\paragraph*{Local-state simulation.}

Several simulation methods already exploit local structure to reduce the information needed for dynamics. Information-lattice methods and local-information time evolution evolve overlapping reduced density matrices and reconstruct larger regions using quantum recovery~\cite{kvorning2022time,artiaco2024efficient}. Their local information is quantum CMI for the corresponding overlapping intervals. In contrast to these density-matrix methods, which have so far been formulated for one-dimensional systems, Patchwork Propagation stores Pauli moments on overlapping patches of an arbitrary interaction graph and closes the evolution with a classical conditional prediction in each required measurement setting, so that its accuracy is governed by the measured CMI and not by the quantum CMI. Compressed minimum-purity time evolution instead uses an affine reconstruction selected by purity~\cite{bhateja2026compressed}. Density matrix truncation protects local observables while compressing a matrix product density operator~\cite{white2018quantum}, whereas belief-propagation tensor-network methods approximate the environments needed for evolution and observable evaluation~\cite{tindall2023efficient}. \\

\paragraph*{Classical block reconstruction.}

Classical block reconstruction provides a particularly close precedent for the sewing rule. Local-structure methods retain overlapping probability distributions, extend them through conditional products, evolve the extension, and retain the resulting local distributions~\cite{gutowitz1987local,fuks2013construction}. Finite-memory reconstruction and its relative-entropy relation to measured CMI also appear in the study of classical distributions obtained from matrix product states~\cite{aragones2021classical}. Our construction applies this conditional prediction separately in the measurement settings required by the missing Pauli moments. Quantum and measured CMI must be distinguished because measuring the conditioning region can discard predictive information. Our guarantees bound the fresh prediction errors through measured CMI and control their subsequent amplification through the closure iteration.\\

\paragraph*{Spatial Markovianity in circuit simulation.}

Spatial Markovianity also provides a sufficient condition for classical circuit sampling. The Patching algorithm in Ref.~\cite{napp2022efficient} constructs approximate output distributions for shallow two-dimensional circuits using decay of the classical CMI. Refs.~\cite{lee2025classical,zhang2025classically} apply related conditional-predictability criteria to noisy circuits, with Ref.~\cite{zhang2025classically} proving approximate Markovianity above a noise threshold. These algorithms reconstruct a final measurement distribution, while conditional Pauli closure repeatedly predicts missing moments as the local state information evolves.\\

\paragraph*{Geometric and weight truncation.}

Geometric truncation limits the spatial extent of the operators retained during evolution. In Ref.~\cite{holden2026diameter}, diameter-truncated operator evolution discards strings extending beyond a chosen spatial diameter and uses the resulting dynamics to compute local correlation functions and transport properties. Guarantees for truncation by Pauli weight appear in Ref.~\cite{angrisani2024classically} for observable estimation in locally scrambling circuits. Weight limits the number of nonidentity factors, whereas diameter limits their spatial extent. For noisy geometrically local circuits, Ref.~\cite{nelson2025limitations} also bounds contributions supported on long connected paths after coarse-graining. Our support-truncated version similarly restricts moment evolution to the chosen patches, while conditional closure estimates the missing inputs from their overlaps.\\

\paragraph*{Cluster expansions and cumulant closures.}

Cluster expansions provide a complementary route to replacing a many-body calculation with contributions from smaller regions. Linked-cluster methods organize quantities into contributions from connected clusters and can give efficient algorithms for partition functions and thermal observables of bounded-degree local spin systems at sufficiently high temperatures~\cite{mann2024algorithmic}. Truncating connected clusters of spatial blocks also gives a polynomial-time sampler for geometrically local unital circuits with local depolarizing noise beyond a noise-dependent depth independent of system size~\cite{nelson2026polynomial}. Cumulant closures instead approximate moment dynamics by neglecting connected correlations above a chosen order~\cite{plankensteiner2022quantumcumulants}. Our patch representation retains every correlation supported within the chosen regions, while conditional closure predicts missing moments using their overlaps. The relevant assumption is conditional predictability across these regions, rather than vanishing higher-order cumulants. Strong correlations can therefore remain accessible when the conditioning region explains their dependence.\\

\begin{figure*}
    \centering
    \includegraphics{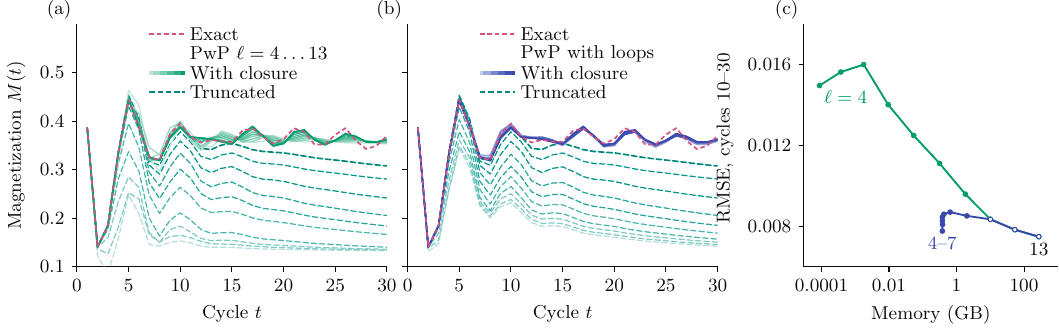}
    \caption{\textbf{The 28-qubit system against its exact dynamics.} Magnetization $M(t)$ on (a)~the plain expansion and (b)~loops + expansion at patch sizes $\ell=4$ to 13 with closure, lighter for smaller $\ell$, each with the exact dynamics (pink, dashed), and both supports truncated instead of closed at $\ell=4$ to 13 (teal, dashed). From $\ell=12$ on, the plain expansion contains every loop, and the two supports coincide. (c)~Root-mean-square error of $M(t)$ against the exact dynamics over cycles 10 to 30 as a function of the memory of the propagation cache, the stored coefficients and the vectors that the gates write into, in single precision. The memory is measured up to $\ell=10$ (filled markers) and estimated beyond from the number of Pauli strings at the bytes per string of $\ell=10$ (open markers).}
    \label{fig:patch28ladders}
\end{figure*}

\medskip

\paragraph*{Thermal states.}

Earlier work establishes decaying \textit{quantum} CMI for one-dimensional Gibbs states~\cite{kato2019quantum} and around shielded local regions on bounded-degree graphs at arbitrary finite temperature~\cite{chen2025quantum}. For measurement outcomes, high-temperature Gibbs states admit a local classical description under translation-invariant lattice assumptions~\cite{de2015locality}. Yin and Lucas give a polynomial-time classical sampler for high-temperature quantum Gibbs states and prove decay of connected two-qubit correlations after conditioning on computational-basis outcomes~\cite{yin2023polynomial}. Very recently, while we were finalizing this work, Ref.~\cite{kim2026high} established high-temperature decay of quantum CMI for arbitrary disjoint regions in qudit systems. Their bound also holds after arbitrary independent single-site channels, including measurements. Our parallel work in Appendix~\ref{thermal-cmi:appendix} bounds the measured CMI for a single target qubit in local Pauli measurement axes and connects this bound directly to conditional closure. Compared with Ref.~\cite{kim2026high}, our result has this narrower scope but allows bounded-degree graphs without assuming polynomial neighborhood growth and gives a less restrictive explicit temperature threshold for the kagome example.
\medskip

We thus see that closure mechanisms and spatial Markovianity have precedents across quantum information, many-body physics, and classical simulation, but their practical power for simulating structured many-body dynamics is arguably not yet widely appreciated. This is reflected in Ref.~\cite{leviatan2026resolving}, where the sparse Pauli-propagation benchmark retained approximately $10^{12}$ strings across more than $10^4$ supercomputer nodes, yet failed to resolve the late-time oscillations. The tensor-network simulations also failed to converge in this regime. Our method recovers these oscillations with modest computational resources by predicting missing moments from nearby retained information, as shown in Fig.~\ref{fig:qedma-floquet}. Spatial predictability can therefore guide the choice of representation that makes a demanding quantum experiment classically accessible.

\section{Additional numerical results for the heavy-hex Floquet dynamics}\label{app:patch28}

In this appendix, we provide additional numerical results for the tilted-field Ising Floquet circuit of Fig.~\ref{fig:qedma-floquet}. The 51- and 74-qubit lattices of the experiment are too large for an exact reference. We therefore return to the 28-qubit system of Fig.~\ref{fig:patch28geometry}, the three loops of the lattice that meet at one hub, for which a state-vector simulation gives the exact dynamics over all 30 cycles. On this system we study how the results depend on the patch size and on the depth of the conditional closure.

\emph{Patch size.} Figure~\ref{fig:patch28ladders} shows the magnetization for the plain expansion, which uses all connected sets of up to $\ell$ qubits as patches, and for the same sets with the three loops added, at $\ell=4$ to 13 with closure and with truncation. Panel (c) collects the error over cycles 10 to 30 against the memory of each run. With closure, the plain expansion approaches the accuracy of the loop-augmented supports as $\ell$ grows, while the latter show little further improvement over the tested range. However, the loops reach a given error with one to two orders of magnitude less memory, which is the saving reported in the main text. From $\ell=12$ on, the plain expansion contains every loop and the two supports coincide. Truncation, in contrast, loses the plateau at every $\ell$.

\begin{figure*}
    \centering
    \includegraphics{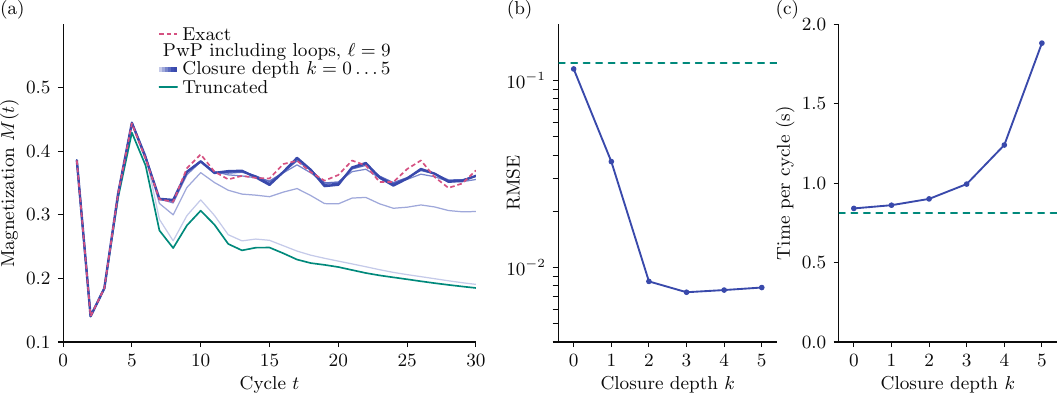}
    \caption{\textbf{Closure depth on the 28-qubit system.} (a)~Magnetization $M(t)$ on loops + expansion at $\ell=9$ with the closure conditioned on the nearest $k=0$ to 5 qubits, lighter for smaller $k$, and truncated instead of closed (teal), with the exact dynamics (pink, dashed). (b)~Root-mean-square error of $M(t)$ against the exact dynamics over cycles 1 to 30 and (c)~wall time per cycle on 16 threads as a function of $k$, with the truncated run as a dashed line.}
    \label{fig:patch28depth}
\end{figure*}

\emph{Closure depth.} In the main text, we have used a conditioning depth of $k=3$, mentioning that we found it to be the sweet spot in terms of accuracy per computing resources. Let us again look at the 3-loop variant of Fig.~\ref{fig:qedma-floquet} that was also showcased in Fig.~\ref{fig:patch28geometry}. On this 28-qubit case, we can study the magnetization dynamics in more detail and compare it to exact state vector simulation. Here we build a covering using all connected sets of sites up to size $\ell=9$ in addition to three patches of size 12 covering one loop each. Our results sweeping the conditioning depth $k$ can be seen in Fig.~\ref{fig:patch28depth}. $k=0$ is in effect a mean-field correction to truncation, while $k=4,5$ provide no evidently improved accuracy while incurring runtime overhead. 

\section{Additional numerical data for the Fermi-Hubbard dynamics}\label{app:hubbard}

In this appendix, we describe our implementation of \algfull{} in the Dirac operator basis in more detail, and provide additional numerical results supporting our findings in Fig.~\ref{fig:hubbard6x6}. 

We write a patch $S$ as a set of fermionic modes $j$, where a mode is a site for spinless fermions and a site with a spin, $j=(i,\sigma)$, for spinful ones. In the spinful simulations, the patch-size cutoff $\ell$ counts physical lattice sites, each containing two modes. A patch on $\ell$ physical sites therefore contains $2\ell$ modes. The basis $\mathcal P(S)$ consists of the $4^{|S|}$ Dirac strings $W$, each of which is a product of one of the operators $\mathbb{I}$, $\mathbb{I}-2n_j$, $c_j^\dagger$ and $c_j$ per mode of $S$, where $n_j=c_j^\dagger c_j$. The moments $m_W=\operatorname{Tr}[\rho_S W]$ of these strings specify the RDM of the fermionic patch through
\begin{equation}
\rho_S=2^{-|S|}\sum_{W\in\mathcal P(S)}2^{k_W}\,m_W\,W^\dagger,
\label{eq:dirac-patch}
\end{equation}
where $k_W$ is the number of $c^\dagger$ and $c$ operators in $W$. This expansion is the counterpart of Eq.~\eqref{eq:patch}, where the adjoint and the factor $2^{k_W}$ appear because $c^\dagger$ and $c$ are not Hermitian and are thus normalized differently from $\mathbb{I}$ and $\mathbb{I}-2n$. Ref.~\cite{naidu2026dirac} builds its Dirac strings from $n_j$ rather than $\mathbb{I}-2n_j$. Our choice makes the strings orthogonal under the Hilbert--Schmidt inner product, so that the moments specify $\rho_S$ through Eq.~\eqref{eq:dirac-patch}.
A gate $U$ updates the moments as in Eq.~\eqref{eq:general_update} via 
\begin{equation}
m_W'=\operatorname{Tr}[\rho\,U^\dagger WU],
\label{eq:dirac-update}
\end{equation}
where $U^\dagger WU$ is a sum of only a few strings for typical gates. Since $U^\dagger WU$ is the product of the transformed factors of $W$, the action of a gate on $c_j$ fixes those on $c_j^\dagger$ and $\mathbb{I}-2n_j$. Consider the hopping gate $U=e^{-i\theta h_{ij}}$ generated by the hopping term $h_{ij}=-\sum_{\sigma}\bigl(e^{i\phi_{ij}}c^\dagger_{i\sigma}c_{j\sigma}+\mathrm{h.c.}\bigr)$ of Eq.~\eqref{eq:hubbard}, which rotates the operators of sites $i$ and $j$ into each other,
\begin{equation}
U^\dagger c_{i\sigma}U=\cos\theta\,c_{i\sigma}+ie^{i\phi_{ij}}\sin\theta\,c_{j\sigma}, 
\label{eq:dirac-hop}
\end{equation}
and the same holds with $i$ and $j$ exchanged, where $\phi_{ji}=-\phi_{ij}$. The interaction gate $U=e^{-i\theta n_{i\uparrow}n_{i\downarrow}}$ instead gives the operators of one spin a phase depending on the occupation of the other, for example,
\begin{equation}
U^\dagger c_{i\uparrow}U=e^{-i\theta n_{i\downarrow}}c_{i\uparrow}=\frac{1+e^{-i\theta}}{2}\,c_{i\uparrow}+\frac{1-e^{-i\theta}}{2}\,(\mathbb{I}-2n_{i\downarrow})\,c_{i\uparrow},
\label{eq:dirac-interaction}
\end{equation}
where both terms are strings of the basis, and likewise with the spins exchanged. Ref.~\cite{naidu2026dirac} gives these rules for further gates, such as double excitations and density-assisted hopping. Strings that extend beyond the patches have no stored moment, and truncation sets their moments to zero.

Let us now turn our attention to the Fermi-Hubbard simulation from Ref.~\cite{alam2025programmable}. The initial state is the N\'eel state with one hole, which sits at site $(2,2)$ of the $6\times6$ lattice and at site $(1,1)$ of the $4\times4$ lattice, with columns and rows counted from zero. That is, every site except the hole holds a single fermion, with spin up and spin down alternating between neighboring sites. This is a product state over the modes $j=(i,\sigma)$, so each patch RDM is a product of single-mode states,
\begin{equation}
\begin{split}
\rho_S&=\prod_{j\in S}\frac{\mathbb{I}+s_j(\mathbb{I}-2n_j)}{2}\\
&=2^{-|S|}\sum_{A\subseteq S}\,\prod_{j\in A}s_j(\mathbb{I}-2n_j),
\end{split}
\label{eq:neel}
\end{equation}
with $s_j=-1$ for an occupied mode and $s_j=+1$ for an empty one. By Eq.~\eqref{eq:dirac-patch}, the initial moments are thus $m_W=\prod_{j\in A}s_j$ for the strings $W=\prod_{j\in A}(\mathbb{I}-2n_j)$, and $m_W=0$ for every string that contains a $c_j^\dagger$ or a $c_j$. Because the initial state has a fixed number of fermions of each spin and the circuit conserves them, a string has a nonzero moment only if it holds as many $c^\dagger$ as $c$ of each spin. We store only the moments of these number-conserving strings, as in Ref.~\cite{naidu2026dirac}, which are $\binom{2m}{m}$ of the $4^m$ strings on $m$ modes of one spin.

The measured quantity is the staggered magnetization on the $L\times L$ lattice,
\begin{equation}
M_s(t)=\frac{1}{L^2}\sum_i(-1)^{i}\langle n_{i\uparrow}-n_{i\downarrow}\rangle,
\end{equation}
where the sign $(-1)^i$ alternates between neighboring sites such that $M_s(0)=1-1/L^2$. Since $n_{i\sigma}=\bigl(\mathbb{I}-(\mathbb{I}-2n_{i\sigma})\bigr)/2$, $M_s$ is a sum of single-mode moments, and Eq.~\eqref{eq:retained-readout} gives it directly from the propagated moments.

To supplement the $6\times6$ lattice simulation of Fig.~\ref{fig:hubbard6x6}, we here compare \algfull{} on the $4\times4$ lattice against the exact circuit simulation and Majorana propagation~\cite{miller2025simulation,d2025majorana} via the MajoranaPropagation.jl package. Note that Majorana propagation propagates the observable $M_s$ in the Heisenberg picture, but it should otherwise yield the same results. 

\begin{figure*}
    \centering
    \includegraphics{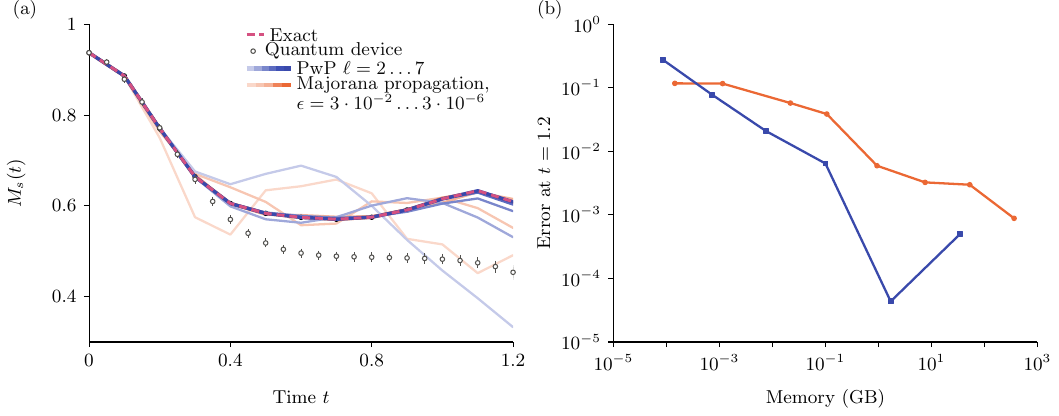}
    \caption{\textbf{Fermi-Hubbard dynamics on a $4\times4$ lattice against the exact circuit simulation.} (a)~Staggered magnetization $M_s(t)$ under the circuit of Fig.~\ref{fig:hubbard6x6} on a $4\times4$ lattice. Patchwork Propagation in the Dirac operator basis at patch sizes $\ell=2$ to 7 and Majorana propagation without a weight limit at coefficient thresholds $\epsilon=3\cdot10^{-2}$ to $3\cdot10^{-6}$, lighter for the less accurate runs and with markers on the most accurate run of Majorana propagation, the exact circuit simulation (dashed pink) and the error-mitigated hardware data of Ref.~\cite{alam2025programmable} (circles). (b)~Error of $M_s$ at $t=1.2$ against the exact circuit simulation as a function of the memory of the data structure. Every point is one run, from the smallest $\ell$ or the largest $\epsilon$ on the left.}
    \label{fig:hubbard4x4}
\end{figure*}

Figure~\ref{fig:hubbard4x4} shows $M_s(t)$ from both methods next to the exact circuit and the hardware data. We sweep the patch size $\ell$ for \algfull{} and the truncation threshold $\epsilon$ of coefficients in Majorana propagation to measure the accuracy per memory usage of the implementations. Increasing memory substantially reduces the errors of both methods over much of the tested range, although the final-time error is not monotone in patch size. The sampled runs suggest a favorable error--memory trade-off for \algfull{}. This is, of course, implementation-dependent, but we expect the gap to widen in larger systems, given that \algfull{} does not store the increasingly heavy operators in tandem with their moments.

It is also worth noting that Ref.~\cite{alam2025programmable} reports a different expectation curve for Majorana propagation, and suggests it may be converged. This is because that work employed additional truncations based on properties of the Majorana operators, not just their coefficient magnitudes, which hid the fact that the curve was not converged. Still, \algfull{} appears to outperform Majorana propagation in this case, even without closure. We have attempted implementing fermionic closures, but have not yet found one that consistently improves the accuracy.

\section{Dynamical regimes and closure diagnostics for the tilted-field Ising circuit}
\label{app:floquet-regime-diagnostics}

\medskip

\paragraph*{Error and representation measures.}

The error ratios in Fig.~\ref{fig:qedma-floquet}(c) compare methods at a representation count $N_{\mathrm c}=5409$.  The count $N_{\mathrm c}$ includes one real coefficient per retained Pauli moment or Pauli-propagation string and two per complex tensor entry. It records the peak representation size up to the target cycle and excludes auxiliary storage. For the patchwork vs. tensor-network comparisons, the error is the root mean square over the 261 local Pauli moments and cycles 21--30. For the patchwork vs. Pauli-propagation comparison, both methods are assessed using the root mean square magnetization error over the same cycles. The errors are interpolated from resource sweeps and floored at $10^{-3}$ before forming the ratios.

\medskip

\paragraph*{Measuring conditional dependence along a trajectory.}

The lower row of Fig.~\ref{fig:regime-cuts} tracks the same 64 missing-moment predictions across all four trajectories. For this diagnostic, we store the moments of every Pauli string supported within a connected patch of at most six qubits. At each of the 22 $ZZ$ gates, we sample uniformly without replacement from those strings whose update requires an unstored moment, taking three strings on 20 edges and two on each of the other two. For each missing string, $a$ is the added site and $R$ contains its other nonidentity sites. We select up to $k$ sites of $R$ in order of graph distance from $a$, breaking ties by site index. A site joins the conditioning region $C$ if $C\cup\{a\}$ still fits inside a retained patch after its inclusion.

At the ends of cycles 1--10, 15, 20, 25, and 30, we compute the joint outcome probabilities from the exact state in the Pauli axes of each missing string. Each plotted point is the arithmetic mean of the measured CMI, $I(\mathcal X^{(a)}:\mathcal X^{(R\setminus C)}\mid\mathcal X^{(C)})$, over the 64 queries for $k=0,1,3$, or $5$. Keeping the queries fixed isolates the effect of conditioning on more outcomes. The curves describe typical conditional dependence at cycle boundaries, while Eq.~\eqref{eq:fresh} bounds the error of an individual prediction in its pre-gate state, with CMI expressed in nats.

\medskip

\paragraph*{Drawing the regime boundaries.}

The dynamical regimes in Fig.~\ref{fig:qedma-floquet}(c) and Fig.~\ref{fig:regime-cuts} distinguish how the initial polarization persists or relaxes over the simulated time window. In the \emph{frozen} regime, the system retains a large magnetization, while the \emph{oscillating} regime exhibits pronounced magnetization oscillations. In the \emph{prethermal} regime, the magnetization remains near a nonzero plateau with only slow drift. The \emph{thermalizing} regime shows appreciable ongoing relaxation, while in the \emph{thermal} regime the magnetization has already relaxed close to zero.

We identify these regimes from the exact magnetization $M(t)$ of the 21-qubit system over 30 Floquet cycles. We scan a uniform $117\times117$ grid in $(h_x/J,h_z/J)\in[0,4.5]^2$ and write $\overline M_{u:v}$ for the mean magnetization over cycles $u$ through $v$. To distinguish relaxation from persistent oscillations, we record the largest absolute magnetization over cycles 20--30 and the root mean square deviation from a linear fit over cycles 5--30. The latter measures the oscillation amplitude after removing the overall drift. We calibrate both against fluctuations at strong transverse fields ($h_x/J\ge3$). Over these reference points, the 97.5th percentile of the first quantity is $\epsilon_M\simeq0.0401$, and the 99th percentile of the second is $\epsilon_A\simeq0.0225$.

We assign each field point to the first regime whose criterion it meets. A trajectory is \emph{thermal} if $|M(t)|<\epsilon_M$ throughout cycles 20--30, \emph{oscillating} if its oscillation amplitude exceeds $3\epsilon_A$, and \emph{frozen} if $\overline M_{20:30}\ge1/2$. For the remaining trajectories, we estimate how long the late-time magnetization would take to change by its own magnitude at the observed drift rate,
\begin{equation}
\tau=\frac{10.5\,|\overline M_{20:30}|}{|\overline M_{10:19}-\overline M_{20:30}|}.
\end{equation}
The two averaging windows are centered 10.5 cycles apart. We label a trajectory \emph{prethermal} if $\tau\ge90$ cycles and \emph{thermalizing} otherwise. To draw the boundaries, we retain the largest connected region of each label and assign isolated pieces to the nearest retained region. We smooth each region's indicator with a Gaussian of standard deviation $0.08J$ and draw the contours where the two largest smoothed indicators coincide. These boundaries provide an approximate guide to the dynamics of this finite system over the simulated time window, with their precise locations dependent on the chosen classification thresholds and smoothing procedure.

\end{document}